\documentclass[preprint,12pt]{elsarticle}
\usepackage[T1]{fontenc}
\usepackage{amsmath,amssymb}
\usepackage{booktabs}
\usepackage{adjustbox}
\usepackage{graphicx}
\usepackage[hidelinks]{hyperref}
\usepackage[table]{xcolor}
\usepackage{tikz}
\usetikzlibrary{positioning,arrows.meta,fit,calc,decorations.pathreplacing}
\definecolor{bestall}{RGB}{198,239,206}
\definecolor{bestgrp}{RGB}{214,230,247}
\biboptions{numbers,sort&compress}
\journal{(target journal to be decided)}

\newif\ifblind\blindfalse 

\begin{document}
\begin{frontmatter}
\title{When does federated intrusion detection help? Personalisation and robust aggregation under cross-testbed heterogeneity}

\author[femto]{Hassan N. Noura\corref{cor}}
\ead{hassan.noura@umlp.fr}
\author[deepvu]{Ola Salman}
\cortext[cor]{Corresponding author.}
\affiliation[femto]{organization={Institut FEMTO-ST, CNRS UMR 6174, IUT Nord Franche-Comt\'e, Universit\'e Marie et Louis Pasteur},
  city={Belfort}, postcode={90000}, country={France}}
\affiliation[deepvu]{organization={DeepVu}, state={California}, country={USA}}

\begin{abstract}
Internet-of-Things (IoT) operators rarely share network traffic, so an intrusion detector must either transfer from other sites or be learned jointly without pooling records. This paper treats three public IoT testbeds, CICIoT2023 (consumer), CICIoMT2024 (medical) and CIC IIoT 2025 (industrial), rebuilt at packet level in IoT-PRISM, as federated clients of a multilayer perceptron, scored on the test side of a time-block split over three draws. A model trained on one testbed fails on the others (category macro F1 0.28--0.64), and each client's own model is strong on its own traffic. With six clients and eighteen aggregations, personalised federation (FedPer) and FedAvg with one epoch of local fine-tuning match the clients' own models on average (0.930 and 0.928 against 0.929), but not per testbed: the medical client loses 2--4 points and the industrial client gains 1.4--1.8. Without any attacker, Krum and Multi-Krum exclude the honest industrial client (0.43 and 0.49 on it); with two clients per testbed Multi-Krum keeps every testbed and resists a sign-flipping client, which points to under-representation as the cause. Sign flipping breaks FedAvg (0.909 to 0.538 on the honest clients), while norm clipping keeps the honest clients near their attack-free level in the unbalanced federation. A medical site with 5\% of its records and a site that joins after training gain little: the first reaches its own model's level only with personalisation or fine-tuning, and the second gets no reliable head start. A per-client threshold cuts FedAvg's false alarms on the industrial client from 7.9\% to 1.4\%, with 0.22\% of attacks missed.
\end{abstract}

\end{frontmatter}

\section{Introduction}\label{sec:intro}
Network intrusion detection systems (IDSs) for the Internet of Things (IoT) are trained on labelled traffic of a testbed or a deployment. Operators of different networks rarely share such traffic: it reveals devices, addresses and behaviour, and in medical or industrial settings it may fall under confidentiality rules. Federated learning (FL)~\cite{mcmahan2017fedavg,kairouz2021advances,li2020challenges} lets several sites train one model by exchanging model weights instead of records, and it has been proposed repeatedly for IoT intrusion and anomaly detection~\cite{nguyen2019diot,rahman2020iotfl,mothukuri2022flad,popoola2022zeroday,campos2022flids}, as surveys of the field document~\cite{lavaur2022evolution,agrawal2022flids}. Two questions decide whether it is worth the effort. First, does a model learned with other sites detect attacks on a site's own later traffic as well as a model trained on pooled data, or as the site's own model? Second, which aggregation copes with clients that differ in devices, protocols and attack mix, the non-IID setting in which plain averaging is known to degrade~\cite{zhao2018noniid,li2022noniid}?

Most published FL-IDS studies split one dataset into artificial clients, score random splits of the same period and report a single aggregation~\cite{campos2022flids,agrawal2022flids}, although random splits of time-ordered security data are known to overstate detection~\cite{pendlebury2019tesseract,arp2022dos}. This paper uses three real and different testbeds as the three clients: CICIoT2023 (105 consumer IoT devices)~\cite{neto2023ciciot}, CICIoMT2024 (medical devices over Wi-Fi and MQTT)~\cite{dadkhah2024ciciomt} and CIC IIoT 2025 (industrial sensors)~\cite{firouzi2025datasense}, in IoT-PRISM, a packet-level rebuild with rule-derived, sender-based labels and a common feature set~\cite{datadescriptor,noura2026iotprism}. Each client is scored on the test pieces of the release's split in time, not on a random split.

The contributions are:
\begin{enumerate}
\item a federated benchmark with one real testbed per client, a common input set, a split in time per client and paired bootstrap intervals over three draws;
\item a comparison of local, central and seven federated aggregations for a tuned multilayer perceptron (MLP), with the federated settings chosen on validation data only;
\item knowledge distillation from gradient-boosted teachers that never leave their client, as a way to bring the accuracy of tree ensembles into a model that can be averaged;
\item performance-versus-round curves and the benign false-positive rate of every model, which show where federation costs accuracy and false alarms and where training is not finished;
\item a second study with six clients and eighteen aggregations (mean-based, Byzantine-robust and personalised), client-side fine-tuning of the global model and a per-client false-alarm threshold, reported per testbed and for the worst testbed as well as on average;
\item a poisoning study in which one client relabels its attacks as benign or sends reversed updates, which shows that the Byzantine-robust rules penalise an honest client whose traffic differs from the majority, and recover it when an attacker takes its place as the outlier;
\item a third study that records which updates the robust rules keep, repeats the comparison with two clients per testbed, varies the fine-tuning budget, adds a site after training, gives the medical site few training records, and runs adaptive (ALIE, IPM) and targeted label-poisoning attacks;
\item the communication and client computation that federation costs against shipping the records.
\end{enumerate}
None of the aggregations is new; the contribution is empirical: what federation gives and costs each of several genuinely different networks, and where robustness and heterogeneity conflict.

Section~\ref{sec:related} reviews related work. Section~\ref{sec:data} describes the testbeds, the samples and the two client configurations, and Section~\ref{sec:methods} the detector, the aggregations and the evaluation. Sections~\ref{sec:results}, \ref{sec:v3} and~\ref{sec:v4} report the three studies, Section~\ref{sec:discussion} discusses what they mean for practice, and Section~\ref{sec:conclusion} concludes.

\section{Related work}\label{sec:related}
Four lines of work bear on this study: aggregation under client heterogeneity, Byzantine-robust aggregation and poisoning, knowledge distillation in federated learning, and federated intrusion detection for the IoT.

\subsection{Aggregation under heterogeneous clients}
FedAvg~\cite{mcmahan2017fedavg} averages client weights in proportion to client sample size. When client data differ, client updates drift apart and the average can be poor~\cite{zhao2018noniid}; an experimental study of non-IID partitions found that no aggregation is best in every setting~\cite{li2022noniid}. FedProx~\cite{li2020fedprox} adds a proximal term that keeps each client near the global model; FedAdam, FedYogi and FedAdagrad~\cite{reddi2021adaptive} apply an adaptive optimiser to the averaged update on the server; the coordinate-wise median~\cite{yin2018byzantine} replaces the mean by a robust statistic. Server momentum (FedAvgM)~\cite{hsu2019fedavgm}, normalised averaging (FedNova)~\cite{wang2020fednova}, dynamic regularisation (FedDyn)~\cite{acar2021feddyn} and model-contrastive local training (MOON)~\cite{li2021moon} target client drift; personalised methods keep part of the model, or a whole model, on each client (FedPer~\cite{arivazhagan2019fedper}, FedRep~\cite{collins2021fedrep}, Ditto~\cite{li2021ditto}).

\subsection{Byzantine-robust aggregation and poisoning}
Byzantine-robust aggregations bound the influence of a client that sends a poisoned update: Krum and Multi-Krum select the updates closest to the others~\cite{blanchard2017krum}, the trimmed mean and the median act coordinate by coordinate~\cite{yin2018byzantine}, the geometric median~\cite{pillutla2022rfa} and centred clipping~\cite{karimireddy2021cclip} bound the weight of distant updates, and norm clipping bounds every update's norm~\cite{sun2019normclip}. Their attacks range from label flipping on a client's data~\cite{tolpegin2020labelflip} to crafted model updates~\cite{fang2020local}.

\subsection{Knowledge distillation}
Knowledge distillation~\cite{hinton2015distilling} trains a student on the softened outputs of a teacher; in FL it has been used to exchange knowledge between heterogeneous client models through predictions on shared data~\cite{li2019fedmd} and to fuse client models on the server~\cite{lin2020feddf}, whereas here each client distils its own teacher locally and only the student is averaged. On tabular flow features, tree ensembles such as XGBoost~\cite{chen2016xgboost} and LightGBM~\cite{ke2017lightgbm} are strong baselines~\cite{grinsztajn2022tree}, but they cannot be averaged weight by weight; this motivates distilling them into a neural network that can.

\subsection{Federated intrusion detection for the IoT}
For IoT intrusion detection, \citet{nguyen2019diot} learn per-device-type anomaly models with FL, \citet{rahman2020iotfl} compare centralised, on-device and federated training on one dataset split across clients, \citet{mothukuri2022flad} and \citet{popoola2022zeroday} train federated recurrent and deep detectors on partitions of public IoT datasets, Edge-IIoTset~\cite{ferrag2022edgeiiotset} was released with a federated evaluation, and \citet{campos2022flids} review FL-IDS studies and note the scarcity of evaluations with heterogeneous, realistic clients. Two recent studies are closest to this one. \citet{bilal2026datasetcentric} federate several public IoT intrusion datasets with harmonised features and labels, evaluate cross-dataset generalisation and compare FedAvg, FedProx and FedNova on the combined federation; \citet{garcia2026hybrid} cluster heterogeneous IoT clients to guide federated intrusion detection. This paper differs in four ways: the clients are packet-level rebuilds of three testbeds with sender-derived labels, one input set and a time-block split; it compares eighteen aggregations, including Byzantine-robust and personalised ones; it measures what the robust rules cost honest clients whose traffic differs from the majority, with and without an attacker; and it reports per-client false-alarm thresholds and the communication cost.

\section{Data and clients}\label{sec:data}
This section describes the three testbeds and the two tasks, how each client's training, validation and test samples are drawn, and the client configurations on which the three studies are built (Fig.~\ref{fig:scheme}).

\subsection{Testbeds, tasks and split}\label{sec:testbeds}
The three clients are the three datasets of IoT-PRISM release~1.3~\cite{datadescriptor,noura2026iotprism}, with the release's split in time: the pieces of a multi-piece capture go whole to training or test, so that the two sides interleave in time, and a single-file capture is cut into time blocks; every change of side is a gap at which the extractor discards its state. Test records are therefore not later than every training record, but no record's history crosses the split. The labels are the release's rule-derived, sender-based reference labels, not independently verified ground truth. The models use the 180 inputs that do not depend on traffic history, because the CIC IIoT 2025 recordings last one minute and history features would differ in meaning between clients. Two tasks are studied: binary (benign or attack) and the attack categories, with labels BENIGN, DDoS, DoS, Recon and Spoofing in all three clients, Mirai, Web and BruteForce in CICIoT2023 and CIC IIoT 2025, and MQTT in CICIoMT2024. Every model has one output per category of the union, nine in all; a class absent from a client's training sample has zero weight in that client's loss. Such a class is never a target on that client, and since the label-smoothing term of the loss is weighted by the same class weights, it adds no mass to it either; through the softmax normalisation, however, the client's records still push its output down. The outputs are not masked, so every model can predict all nine categories. In distillation, a teacher gives probability zero (clipped below at $10^{-7}$) to the classes absent from its client. Macro F1 is computed over the classes present in a client's test sample; a prediction of another class counts as an error of the true class.

\subsection{Training, validation and test samples}\label{sec:samples}
Each client keeps at most 50,000 training records per behavioural label of the release on its training side (a label names one attack or benign activity and is finer than the categories, so a category spans several labels); the training pools then hold 1,024,415 records for CICIoT2023, 245,958 for CICIoMT2024 and 839,890 for CIC IIoT 2025, after the validation hold-out, and the test sample holds at most 6,000 records per label (18,000 benign) of its test side. 15\% of the training records of each label are held out for validation per draw; the held-out records are excluded from every training pool, from the scaler's sums and from the teachers' folds, and they serve only the choice of the MLP structure, the federated settings and the distillation settings and, in the binary task, the per-client threshold. Every round, each client takes the next unseen part of each label's training pool, of a fixed size per label (8,000 for CICIoT2023 and CICIoMT2024 and 4,000 for CIC IIoT 2025, three times as many benign records), and once a label's pool is used up it draws random samples of the same size, without replacement; a label with fewer records than the quota contributes all of them. Central training pools the same round samples of the three clients, so central and federated models see the same records. The per-label sizes are the learning-curve sizes at which a reference XGBoost reaches within 0.005 of its best category macro F1 on each dataset.

\subsection{Client configurations}\label{sec:configs}
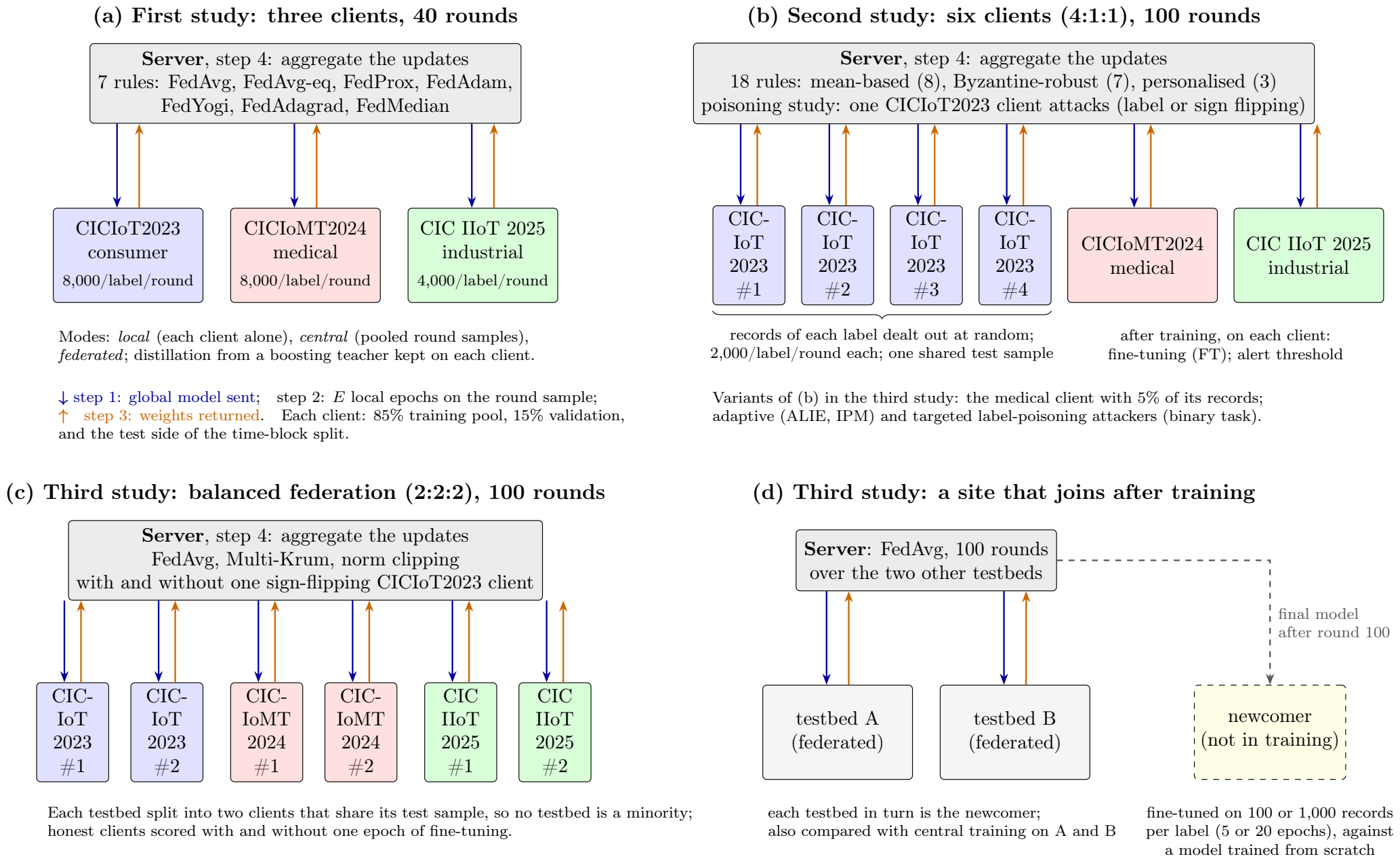
\begin{figure*}[!t]
\centering
\resizebox{\textwidth}{!}{%
\begin{tikzpicture}[
  font=\footnotesize,
  srv/.style={draw, rounded corners=2pt, fill=gray!15, minimum height=11mm, align=center, inner sep=4pt},
  cli/.style={draw, rounded corners=2pt, minimum height=17mm, align=center, inner sep=3pt},
  con/.style={cli, fill=blue!12},
  med/.style={cli, fill=red!12},
  ind/.style={cli, fill=green!15},
  dn/.style={-{Stealth[length=2mm]}, thick, blue!60!black},
  up/.style={-{Stealth[length=2mm]}, thick, orange!80!black},
  note/.style={align=left, font=\scriptsize},
  ttl/.style={font=\small\bfseries}]
\node[ttl] at (3.2,4.3) {(a) First study: three clients, 40 rounds};
\node[srv] (sa) at (3.2,3.1) {\textbf{Server}, step 4: aggregate the updates\\ 7 rules: FedAvg, FedAvg-eq, FedProx, FedAdam,\\ FedYogi, FedAdagrad, FedMedian};
\node[con, minimum width=27mm] (a1) at (0,0) {CICIoT2023\\ consumer\\[2pt] \scriptsize 8,000/label/round};
\node[med, minimum width=27mm] (a2) at (3.2,0) {CICIoMT2024\\ medical\\[2pt] \scriptsize 8,000/label/round};
\node[ind, minimum width=27mm] (a3) at (6.4,0) {CIC IIoT 2025\\ industrial\\[2pt] \scriptsize 4,000/label/round};
\foreach \c in {a1,a2,a3}{
  \draw[dn] ([xshift=-2mm]\c.north |- sa.south) -- ([xshift=-2mm]\c.north);
  \draw[up] ([xshift=2mm]\c.north) -- ([xshift=2mm]\c.north |- sa.south);}
\node[note, anchor=north west] at (-1.4,-1.2) {Modes: \emph{local} (each client alone), \emph{central} (pooled round samples),\\ \emph{federated}; distillation from a boosting teacher kept on each client.};
\begin{scope}[xshift=11.2cm]
\node[ttl] at (4.6,4.3) {(b) Second study: six clients (4:1:1), 100 rounds};
\node[srv] (sb) at (4.6,3.1) {\textbf{Server}, step 4: aggregate the updates\\ 18 rules: mean-based (8), Byzantine-robust (7), personalised (3)\\ poisoning study: one CICIoT2023 client attacks (label or sign flipping)};
\foreach \i/\x in {1/0,2/1.6,3/3.2,4/4.8}{
  \node[con, minimum width=13mm] (b\i) at (\x,0) {CIC-\\IoT\\2023\\ \#\i};}
\node[med, minimum width=27mm] (b5) at (7.1,0) {CICIoMT2024\\ medical};
\node[ind, minimum width=27mm] (b6) at (10.1,0) {CIC IIoT 2025\\ industrial};
\foreach \c in {b1,b2,b3,b4,b5,b6}{
  \draw[dn] ([xshift=-1.5mm]\c.north |- sb.south) -- ([xshift=-1.5mm]\c.north);
  \draw[up] ([xshift=1.5mm]\c.north) -- ([xshift=1.5mm]\c.north |- sb.south);}
\draw[decorate, decoration={brace, mirror, amplitude=4pt}] ([yshift=-1mm]b1.south west) -- ([yshift=-1mm]b4.south east)
  node[midway, below=5pt, note, align=center] {records of each label dealt out at random;\\ 2,000/label/round each; one shared test sample};
\node[note, anchor=north, align=center] at (8.6,-1.2) {after training, on each client:\\ fine-tuning (FT); alert threshold};
\end{scope}
\node[note, anchor=north west] at (-1.4,-2.3) {\textcolor{blue!60!black}{$\boldsymbol{\downarrow}$ step 1: global model sent};\quad step 2: $E$ local epochs on the round sample;\\ \textcolor{orange!80!black}{$\boldsymbol{\uparrow}$ step 3: weights returned}.\quad Each client: 85\% training pool, 15\% validation,\\ and the test side of the time-block split.};
\node[note, anchor=north west] at (10.4,-2.3) {Variants of (b) in the third study: the medical client with 5\% of its records;\\ adaptive (ALIE, IPM) and targeted label-poisoning attackers (binary task).};
\begin{scope}[yshift=-8.6cm]
\node[ttl] at (3.2,4.3) {(c) Third study: balanced federation (2:2:2), 100 rounds};
\node[srv] (sc) at (3.2,3.1) {\textbf{Server}, step 4: aggregate the updates\\ FedAvg, Multi-Krum, norm clipping\\ with and without one sign-flipping CICIoT2023 client};
\foreach \i/\x/\s/\n in {1/-1.0/con/CIC-\\IoT\\2023\\ \#1,2/0.7/con/CIC-\\IoT\\2023\\ \#2,3/2.5/med/CIC-\\IoMT\\2024\\ \#1,4/4.2/med/CIC-\\IoMT\\2024\\ \#2,5/6.0/ind/CIC\\IIoT\\2025\\ \#1,6/7.7/ind/CIC\\IIoT\\2025\\ \#2}{
  \node[\s, minimum width=13mm] (c\i) at (\x,0) {\n};}
\foreach \c in {c1,c2,c3,c4,c5,c6}{
  \draw[dn] ([xshift=-1.5mm]\c.north |- sc.south) -- ([xshift=-1.5mm]\c.north);
  \draw[up] ([xshift=1.5mm]\c.north) -- ([xshift=1.5mm]\c.north |- sc.south);}
\node[note, anchor=north west] at (-1.6,-1.2) {Each testbed split into two clients that share its test sample, so no testbed is a minority;\\ honest clients scored with and without one epoch of fine-tuning.};
\end{scope}
\begin{scope}[xshift=11.2cm, yshift=-8.6cm]
\node[ttl] at (4.6,4.3) {(d) Third study: a site that joins after training};
\node[srv] (sd) at (3.2,3.1) {\textbf{Server}: FedAvg, 100 rounds\\ over the two other testbeds};
\node[cli, fill=gray!8, minimum width=27mm] (d1) at (1.6,0) {testbed A\\ (federated)};
\node[cli, fill=gray!8, minimum width=27mm] (d2) at (4.8,0) {testbed B\\ (federated)};
\node[cli, minimum width=27mm, dashed, fill=yellow!12] (d3) at (9.4,0) {newcomer\\ (not in training)};
\foreach \c in {d1,d2}{
  \draw[dn] ([xshift=-2mm]\c.north |- sd.south) -- ([xshift=-2mm]\c.north);
  \draw[up] ([xshift=2mm]\c.north) -- ([xshift=2mm]\c.north |- sd.south);}
\draw[-{Stealth[length=2mm]}, thick, dashed, gray!70!black] (sd.east) -| node[pos=0.75, right, note, align=left] {final model\\ after round 100} (d3.north);
\node[note, anchor=north, align=center] at (9.4,-1.2) {fine-tuned on 100 or 1,000 records\\ per label (5 or 20 epochs), against\\ a model trained from scratch};
\node[note, anchor=north west] at (0.2,-1.2) {each testbed in turn is the newcomer;\\ also compared with central training on A and B};
\end{scope}
\end{tikzpicture}}
\caption{Client configurations of the studies. (a) First study: each testbed is one client. (b) Second study: CICIoT2023 is split into four clients that share its test sample, CICIoMT2024 and CIC IIoT 2025 stay single clients. (c) Third study, balanced federation: every testbed is split into two clients. (d) Third study, newcomer: two testbeds are federated and the third receives the final model after training. Every round the server sends the global model (1), each client trains it for $E$ local epochs on its round sample (2) and returns the weights (3), and the server aggregates them (4). Records never leave their client; only weights and, once, the sums for the input scaler are shared.}\label{fig:scheme}
\end{figure*}

Three configurations of clients are used, and a fourth arrangement tests a site that joins late (Fig.~\ref{fig:scheme}). In the first study (Fig.~\ref{fig:scheme}a) each testbed is one client, three clients in all, and every model is trained for 40 rounds. Three clients are few for the robust aggregations and the server optimisers, so in the second study (Fig.~\ref{fig:scheme}b) each label's training records of CICIoT2023 are dealt out at random to four clients, which share the CICIoT2023 test sample and take a quarter of its round sample each (2,000 records per label and round); CICIoMT2024 and CIC IIoT 2025 stay single clients, which gives six clients in a 4:1:1 proportion of consumer, medical and industrial sites, trained for 100 rounds. CICIoT2023 is scored as the mean of its four clients. The third configuration, used in the third study, removes the imbalance: every testbed is split into two clients in the same way, six clients in a 2:2:2 proportion (Fig.~\ref{fig:scheme}c). To test a site that joins after training, two testbeds are federated as single clients and the third receives the final model and fine-tunes it on a few of its own records (Fig.~\ref{fig:scheme}d). The remaining variants of the third study keep the second configuration: the medical client reduced to 5\% of its training records, and one or two consumer clients acting as adaptive or targeted label-poisoning attackers. In every configuration a round has the same four steps: the server sends the global model, each client trains it on its round sample, sends the result back, and the server aggregates.

\section{Methods}\label{sec:methods}
This section gives the detector, the training modes and aggregations of the first two configurations, distillation from boosting teachers, personalisation and calibration, the poisoning attacks, the threat model and the evaluation protocol.

\subsection{Detector}\label{sec:model}
The detector is an MLP whose structure was chosen by Bayesian search (Optuna~\cite{akiba2019optuna}, tree-structured Parzen estimator with median pruning) on a validation hold-out of 15\% of the training records per label: two hidden layers of decreasing width (458 units first), GELU activations, layer normalisation, dropout 0.07, cross-entropy with label smoothing 0.07 and square-root inverse-frequency class weights, AdamW with learning rate $2.1\times10^{-3}$, weight decay $1.2\times10^{-3}$ and batches of 2,048 records. The second hidden layer has 229 units (the funnel halves the width); the search ran 30 trials of 15 rounds each. The structure found for the category task is used for both tasks. The loss is PyTorch's weighted cross-entropy with label smoothing $\varepsilon$: each record's term is weighted by the class weight $a_y$ of its label and the batch loss is divided by the sum of these weights, and the smoothing term spreads $\varepsilon$ over the nine classes, each weighted by its own class weight. The class weights are recomputed on every round sample of a client as $a_c=\sqrt{n/(K\,n_c)}$ over the $K$ classes present, with $n_c$ records of class $c$ among $n$, and $a_c=0$ for an absent class. Inputs are transformed by a signed logarithm and standardised with means and variances computed from per-client sums of counts, values and squares of the round-0 samples, so that no record leaves its client. Local models use their client's own sums; federated and central models share one scaler built from the sums of all training clients, which is itself a small amount of information shared between sites.

\subsection{Training modes and aggregations of the first study}\label{sec:m_s1}
Three training modes are compared. \emph{Local}: each client trains its own MLP on its own round samples. \emph{Central}: one MLP is trained on the pooled round samples, the upper reference of a setting in which all data can be shared. \emph{Federated}: each round, every client trains the current global model for $E$ local epochs on its round sample and sends the weights; the server forms the new global model. Local and central models train two epochs per round. All modes run 40 rounds and are scored every five rounds.

The first study compares seven aggregations. FedAvg forms $w^{t+1}=\sum_i \frac{n_i}{\sum_j n_j}\,w_i^{t+1}$, where $n_i$ is the number of records in client $i$'s round sample~\cite{mcmahan2017fedavg}; FedAvg-eq weights the three testbeds equally; FedProx adds $\frac{\mu}{2}\lVert w-w_{\mathrm{global}}\rVert^2$ to the client loss~\cite{li2020fedprox}; FedAdam, FedYogi and FedAdagrad apply the corresponding server optimiser, with $\beta_1=0.9$, $\beta_2=0.99$ and $\tau=10^{-3}$, to the size-weighted mean update~\cite{reddi2021adaptive}; FedMedian takes the coordinate-wise median of the client weights~\cite{yin2018byzantine}. The number of local epochs per round and each aggregation's own setting (FedProx $\mu$, server learning rate) were chosen on the validation hold-out: one local epoch and server learning rate 0.03 for the adaptive optimisers, two epochs for FedAvg and FedProx ($\mu=10^{-3}$), five for FedAvg-eq and FedMedian.

\subsection{Distillation from boosting teachers}\label{sec:m_kd}
Distillation brings the accuracy of tree ensembles, which cannot be averaged, into the MLP. A teacher is a gradient-boosted ensemble: XGBoost, LightGBM, scikit-learn's HistGradientBoosting or the mean of the three. In local and federated distillation each client's teacher is trained on that client's training pool and its probabilities never leave the client; in central distillation the teacher sees the pooled data. The soft targets of the training records are cross-fitted: the pool is split into two stratified halves and each half receives the probabilities of a teacher trained on the other half, so the student does not learn from near one-hot in-sample outputs. The student loss is $(1-\alpha)$ times the cross-entropy plus $\alpha T^2\,\mathrm{KL}(q_{\mathrm{teacher}}\,\Vert\,q_{\mathrm{student}})$~\cite{hinton2015distilling}, where $q_{\mathrm{student}}$ is the softmax of the student's logits divided by $T$ and, since a tree ensemble gives probabilities rather than logits, $q_{\mathrm{teacher},k}=p_k^{1/T}/\sum_j p_j^{1/T}$ with $p_k$ clipped below at $10^{-7}$; the KL term is weighted per record by the class weight of its label. The teacher kind, $\alpha$ and $T$ were chosen by central training on the validation hold-out: LightGBM with $\alpha=0.9$, $T=1$ for the category task (validation macro F1 0.983 against 0.980 without distillation) and XGBoost with $\alpha=0.5$, $T=3$ for the binary task, where no setting improved on the undistilled MLP (0.985 in all cases).

\subsection{Aggregations of the second study}\label{sec:m_v3}
The second study uses the six-client configuration of Section~\ref{sec:configs}. All modes run 100 rounds, scored every five, without teacher distillation. Eighteen aggregations are compared: the mean-based FedAvg, FedProx, FedAdam, FedYogi, FedAvgM (server momentum 0.9)~\cite{hsu2019fedavgm}, FedNova~\cite{wang2020fednova}, FedDyn~\cite{acar2021feddyn} and MOON~\cite{li2021moon}; the robust FedMedian, the trimmed mean (one value dropped at each end of every coordinate)~\cite{yin2018byzantine}, Krum and Multi-Krum~\cite{blanchard2017krum}, the geometric median (Weiszfeld iterations)~\cite{pillutla2022rfa}, centred clipping around the server momentum~\cite{karimireddy2021cclip} and norm clipping~\cite{sun2019normclip}, the last two with the median update norm as radius; and the personalised FedPer and FedRep, which keep the last layer on each client~\cite{arivazhagan2019fedper,collins2021fedrep}, and Ditto, which trains a personal model beside the global one~\cite{li2021ditto}. Krum and Multi-Krum assume one attacker ($f=1$): each update $\Delta w_i$ is scored by the sum of its squared Euclidean distances to its $n-f-2=3$ nearest other updates; Krum takes the update with the lowest score and Multi-Krum averages the $n-f=5$ lowest, without weighting by sample size. This is the Multi-Krum variant evaluated throughout; with $f=1$ its usual condition $n>2f+2$ holds for six clients. The first study's settings are kept for its aggregations; the local epochs and each new aggregation's own setting (FedAvgM server learning rate, FedDyn $\alpha$, MOON $\mu$, Ditto $\lambda$) were chosen on the validation hold-out. The robust rules use two local epochs, except FedMedian, which keeps the first study's five, and the trimmed mean, which also uses five (Table~\ref{tab:v3_comm}). Personalised methods are scored with each client's own model.

\subsection{Personalisation and calibration}\label{sec:m_pers}
Two client-side additions adapt the global model to each client without changing the federation. At every evaluation round each client also fine-tunes a copy of the global model for one epoch on its round sample (FT), or does the same with half of the loss replaced by distillation from the global model's outputs on those records ($\alpha=0.5$, $T=2$; FT+KD), so that the copy adapts to the client while kept close to the federation's knowledge. Neither copy is sent back. In the binary task each client also sets its own alert threshold so that 1\% of the benign records of its validation hold-out raise an alert, and is scored at that threshold.

\subsection{Poisoning}\label{sec:m_poison}
The poisoning study asks what one dishonest client can do. One of the four CICIoT2023 clients attacks the federation in every round, in two ways: \emph{label flipping}, in which it relabels its attack records as benign before local training~\cite{tolpegin2020labelflip}, so that the model learns to miss attacks; and \emph{sign flipping}, in which it sends $w_{\mathrm{global}}-5\,(w_i-w_{\mathrm{global}})$, its update reversed and scaled by five, a simple model-poisoning attack~\cite{fang2020local}. FedAvg and the seven robust aggregations are run for 100 rounds on the category task with the settings of the attack-free runs; the five honest clients are scored and compared with the same clients, draws and test samples of the attack-free runs.

\subsection{Threat model and privacy}\label{sec:m_threat}
The guarantees are those of plain federated averaging, no more. Clients keep their records; they share model weights every round and, once, the sums of counts, values and squares of their inputs for the scaler. The server is assumed honest but sees every client's update, which the robust rules need, since they compare individual updates; no secure aggregation and no differential privacy are used. Federation here therefore means that raw records are not pooled, not that a formal privacy guarantee holds: shared updates and input sums can leak information about the records~\cite{zhu2019dlg}. In the poisoning study the attacker is one authenticated client that follows the protocol but controls its own data or update.

\subsection{Evaluation}\label{sec:m_eval}
All models are scored on the same test samples with the same measures. Each configuration is trained with three draws (seeds 0--2). Every model is scored on each client's test sample: macro F1, benign false-positive rate (FPR) and the share of attack records predicted benign. Local models are also scored on the other clients' test samples (cross-testbed transfer). Differences between two models are tested by a paired bootstrap~\cite{efron1993bootstrap} over test records per draw (1,000 resamples); the tables report how many of the three draws have a 95\% interval above or below zero. Resampling records ignores that records of one capture piece are not independent, so the record-level intervals are too narrow. Every paired difference of the first study was therefore also bootstrapped over 60-second windows of each capture piece and over whole capture pieces, each stratified by behavioural label (1,000 resamples, from the saved test predictions). The median width of the 95\% interval grows from 0.33 points over records to 0.63 over windows and 1.35 over pieces, and the share of the 252 draw-level contrasts whose interval excludes zero falls from 81\% to 61\% and 50\%. Pieces are few (23 in the CICIoMT2024 test sample, 99 in CICIoT2023 and 271 in CIC IIoT 2025), and an attack class held in one piece cannot vary at that level, so the window bootstrap is reported in Table~\ref{tab:paired}. With 84 paired contrasts (the 42 of Table~\ref{tab:paired} and 42 for distillation) and no correction for multiplicity, the counts are descriptive. The three draws reuse the same test pieces with different seeds and samples, so they show the variation of training, not three independent tests. XGBoost trained once on the pooled or local round samples is reported as a tree-ensemble reference. No test record is used for any choice.

\section{First study: three clients}\label{sec:results}
The first study federates the three testbeds as three clients (Fig.~\ref{fig:scheme}a) and compares local training, central training and seven aggregations of an MLP over 40 rounds, on the category and the binary task (Tables~\ref{tab:main_category} and~\ref{tab:main_binary}). The subsections ask, in turn, whether a model trained on one testbed serves the others, how good each client's own model is, what federation costs against central training, how the scores evolve with the rounds and over a longer schedule, and whether distillation from boosting teachers helps.

\begin{table*}[!t]\centering\scriptsize
\caption{Category task: test macro F1 and benign false-positive rate of each client after the last round (round 40 for the MLPs; the tree models are fitted once on the pooled or local round samples); mean $\pm$ s.d.\ over draws 0--2. Local: each client trains alone and is scored on its own test sample. Shaded rows: green, best of the table; blue, best of each group (by mean macro F1 over the three clients).}\label{tab:main_category}
\setlength{\tabcolsep}{3pt}
\begin{tabular}{@{}lcccccc@{}}\toprule
Model & \multicolumn{2}{c}{CICIoT2023} & \multicolumn{2}{c}{CICIoMT2024} & \multicolumn{2}{c}{CIC IIoT 2025}\\
\cmidrule(lr){2-3}\cmidrule(lr){4-5}\cmidrule(lr){6-7}
 & Macro F1 & FPR (\%) & Macro F1 & FPR (\%) & Macro F1 & FPR (\%)\\\midrule
XGBoost, central & 0.926$\pm$0.002 & 1.8$\pm$0.1 & 0.891$\pm$0.002 & 0.4$\pm$0.0 & 0.990$\pm$0.002 & 0.6$\pm$0.0 \\
\rowcolor{bestall}Teacher (LightGBM), central & 0.927$\pm$0.000 & 2.5$\pm$0.0 & 0.900$\pm$0.001 & 0.3$\pm$0.0 & 0.993$\pm$0.002 & 0.4$\pm$0.0 \\
MLP, central & 0.926$\pm$0.002 & 3.0$\pm$0.3 & 0.860$\pm$0.008 & 0.7$\pm$0.2 & 0.954$\pm$0.019 & 2.1$\pm$0.2 \\
MLP, local & 0.924$\pm$0.001 & 2.8$\pm$0.1 & 0.906$\pm$0.002 & 0.2$\pm$0.0 & 0.970$\pm$0.002 & 1.2$\pm$0.9 \\
MLP, central, distilled & 0.924$\pm$0.005 & 3.8$\pm$0.3 & 0.858$\pm$0.010 & 0.8$\pm$0.1 & 0.967$\pm$0.002 & 2.4$\pm$0.2 \\
MLP, local, distilled & 0.930$\pm$0.001 & 2.5$\pm$0.3 & 0.895$\pm$0.008 & 0.3$\pm$0.0 & 0.970$\pm$0.002 & 0.7$\pm$0.5 \\
\midrule
FedAvg & 0.911$\pm$0.002 & 1.4$\pm$0.2 & 0.847$\pm$0.003 & 0.7$\pm$0.1 & 0.936$\pm$0.024 & 2.5$\pm$1.1 \\
FedAvg-eq & 0.907$\pm$0.002 & 1.1$\pm$0.1 & 0.870$\pm$0.002 & 0.4$\pm$0.1 & 0.924$\pm$0.018 & 5.3$\pm$1.6 \\
FedProx & 0.913$\pm$0.006 & 1.4$\pm$0.1 & 0.848$\pm$0.001 & 0.8$\pm$0.1 & 0.874$\pm$0.031 & 14.7$\pm$2.6 \\
FedAdam & 0.913$\pm$0.007 & 1.4$\pm$0.2 & 0.849$\pm$0.007 & 0.6$\pm$0.0 & 0.938$\pm$0.028 & 4.8$\pm$3.0 \\
FedYogi & 0.912$\pm$0.007 & 1.4$\pm$0.2 & 0.851$\pm$0.005 & 0.6$\pm$0.0 & 0.940$\pm$0.027 & 4.6$\pm$2.9 \\
FedAdagrad & 0.904$\pm$0.004 & 1.7$\pm$0.2 & 0.831$\pm$0.016 & 0.9$\pm$0.2 & 0.907$\pm$0.022 & 8.3$\pm$1.6 \\
\rowcolor{bestgrp}FedMedian & 0.894$\pm$0.002 & 1.2$\pm$0.2 & 0.876$\pm$0.005 & 0.4$\pm$0.0 & 0.950$\pm$0.010 & 3.3$\pm$1.4 \\
\midrule
FedAvg, distilled & 0.913$\pm$0.003 & 1.1$\pm$0.2 & 0.848$\pm$0.008 & 0.7$\pm$0.1 & 0.894$\pm$0.009 & 6.9$\pm$2.6 \\
FedAvg-eq, distilled & 0.905$\pm$0.004 & 0.8$\pm$0.0 & 0.871$\pm$0.002 & 0.4$\pm$0.0 & 0.900$\pm$0.028 & 7.4$\pm$2.9 \\
FedProx, distilled & 0.919$\pm$0.002 & 1.2$\pm$0.3 & 0.852$\pm$0.004 & 0.9$\pm$0.1 & 0.870$\pm$0.003 & 11.8$\pm$1.6 \\
FedAdam, distilled & 0.913$\pm$0.002 & 1.2$\pm$0.1 & 0.858$\pm$0.005 & 0.6$\pm$0.1 & 0.925$\pm$0.014 & 4.5$\pm$2.1 \\
\rowcolor{bestgrp}FedYogi, distilled & 0.914$\pm$0.002 & 1.2$\pm$0.2 & 0.858$\pm$0.004 & 0.6$\pm$0.1 & 0.925$\pm$0.017 & 3.9$\pm$1.7 \\
FedAdagrad, distilled & 0.901$\pm$0.004 & 1.4$\pm$0.1 & 0.818$\pm$0.019 & 0.7$\pm$0.0 & 0.927$\pm$0.021 & 5.2$\pm$1.0 \\
FedMedian, distilled & 0.894$\pm$0.010 & 0.9$\pm$0.2 & 0.867$\pm$0.009 & 0.5$\pm$0.2 & 0.931$\pm$0.024 & 5.1$\pm$0.6 \\
\bottomrule\end{tabular}\end{table*}

\begin{table*}[!t]\centering\scriptsize
\caption{Binary task: test macro F1 and benign false-positive rate of each client after the last round (round 40 for the MLPs; the tree models are fitted once on the pooled or local round samples); mean $\pm$ s.d.\ over draws 0--2. Local: each client trains alone and is scored on its own test sample. Shaded rows: green, best of the table; blue, best of each group (by mean macro F1 over the three clients).}\label{tab:main_binary}
\setlength{\tabcolsep}{3pt}
\begin{tabular}{@{}lcccccc@{}}\toprule
Model & \multicolumn{2}{c}{CICIoT2023} & \multicolumn{2}{c}{CICIoMT2024} & \multicolumn{2}{c}{CIC IIoT 2025}\\
\cmidrule(lr){2-3}\cmidrule(lr){4-5}\cmidrule(lr){6-7}
 & Macro F1 & FPR (\%) & Macro F1 & FPR (\%) & Macro F1 & FPR (\%)\\\midrule
XGBoost, central & 0.967$\pm$0.001 & 1.0$\pm$0.0 & 0.999$\pm$0.000 & 0.2$\pm$0.0 & 0.996$\pm$0.000 & 0.3$\pm$0.0 \\
\rowcolor{bestall}Teacher (XGBoost), central & 0.967$\pm$0.000 & 0.8$\pm$0.0 & 0.999$\pm$0.000 & 0.1$\pm$0.0 & 0.997$\pm$0.000 & 0.1$\pm$0.0 \\
MLP, central & 0.959$\pm$0.001 & 1.8$\pm$0.3 & 0.998$\pm$0.000 & 0.4$\pm$0.1 & 0.994$\pm$0.000 & 0.9$\pm$0.2 \\
MLP, local & 0.962$\pm$0.001 & 1.6$\pm$0.1 & 0.999$\pm$0.000 & 0.1$\pm$0.0 & 0.996$\pm$0.001 & 0.3$\pm$0.1 \\
MLP, central, distilled & 0.959$\pm$0.002 & 1.4$\pm$0.2 & 0.998$\pm$0.000 & 0.3$\pm$0.1 & 0.995$\pm$0.000 & 0.4$\pm$0.1 \\
MLP, local, distilled & 0.964$\pm$0.002 & 1.5$\pm$0.1 & 0.999$\pm$0.000 & 0.1$\pm$0.1 & 0.997$\pm$0.000 & 0.3$\pm$0.1 \\
\midrule
FedAvg & 0.953$\pm$0.001 & 0.8$\pm$0.1 & 0.998$\pm$0.000 & 0.4$\pm$0.1 & 0.964$\pm$0.000 & 10.8$\pm$0.2 \\
FedAvg-eq & 0.949$\pm$0.001 & 0.8$\pm$0.1 & 0.999$\pm$0.000 & 0.2$\pm$0.0 & 0.962$\pm$0.007 & 11.5$\pm$2.4 \\
FedProx & 0.949$\pm$0.001 & 0.8$\pm$0.2 & 0.998$\pm$0.000 & 0.4$\pm$0.1 & 0.955$\pm$0.005 & 13.7$\pm$1.8 \\
\rowcolor{bestgrp}FedAdam & 0.951$\pm$0.001 & 1.1$\pm$0.1 & 0.998$\pm$0.000 & 0.3$\pm$0.1 & 0.975$\pm$0.006 & 7.0$\pm$2.0 \\
\rowcolor{bestgrp}FedYogi & 0.951$\pm$0.001 & 1.1$\pm$0.1 & 0.998$\pm$0.000 & 0.3$\pm$0.0 & 0.975$\pm$0.006 & 7.1$\pm$2.0 \\
FedAdagrad & 0.945$\pm$0.001 & 0.7$\pm$0.1 & 0.998$\pm$0.000 & 0.3$\pm$0.0 & 0.967$\pm$0.006 & 9.3$\pm$2.3 \\
FedMedian & 0.947$\pm$0.001 & 0.9$\pm$0.0 & 0.999$\pm$0.000 & 0.2$\pm$0.1 & 0.967$\pm$0.003 & 9.8$\pm$1.0 \\
\midrule
FedAvg, distilled & 0.951$\pm$0.000 & 0.8$\pm$0.1 & 0.998$\pm$0.000 & 0.4$\pm$0.0 & 0.970$\pm$0.006 & 9.0$\pm$1.9 \\
FedAvg-eq, distilled & 0.949$\pm$0.002 & 0.6$\pm$0.1 & 0.999$\pm$0.000 & 0.2$\pm$0.0 & 0.963$\pm$0.007 & 11.2$\pm$2.3 \\
FedProx, distilled & 0.950$\pm$0.001 & 0.7$\pm$0.2 & 0.998$\pm$0.000 & 0.4$\pm$0.0 & 0.965$\pm$0.004 & 10.6$\pm$1.3 \\
FedAdam, distilled & 0.952$\pm$0.001 & 1.0$\pm$0.1 & 0.998$\pm$0.000 & 0.4$\pm$0.1 & 0.977$\pm$0.003 & 6.4$\pm$0.8 \\
\rowcolor{bestgrp}FedYogi, distilled & 0.952$\pm$0.001 & 1.0$\pm$0.1 & 0.998$\pm$0.000 & 0.4$\pm$0.1 & 0.978$\pm$0.003 & 6.1$\pm$1.1 \\
FedAdagrad, distilled & 0.946$\pm$0.002 & 0.7$\pm$0.2 & 0.998$\pm$0.000 & 0.4$\pm$0.0 & 0.972$\pm$0.002 & 7.5$\pm$0.9 \\
FedMedian, distilled & 0.945$\pm$0.002 & 0.7$\pm$0.2 & 0.999$\pm$0.000 & 0.2$\pm$0.1 & 0.980$\pm$0.005 & 5.4$\pm$1.8 \\
\bottomrule\end{tabular}\end{table*}

\subsection{A model trained on one testbed does not transfer}
\begin{figure}[!t]
\centering
\includegraphics[width=\columnwidth]{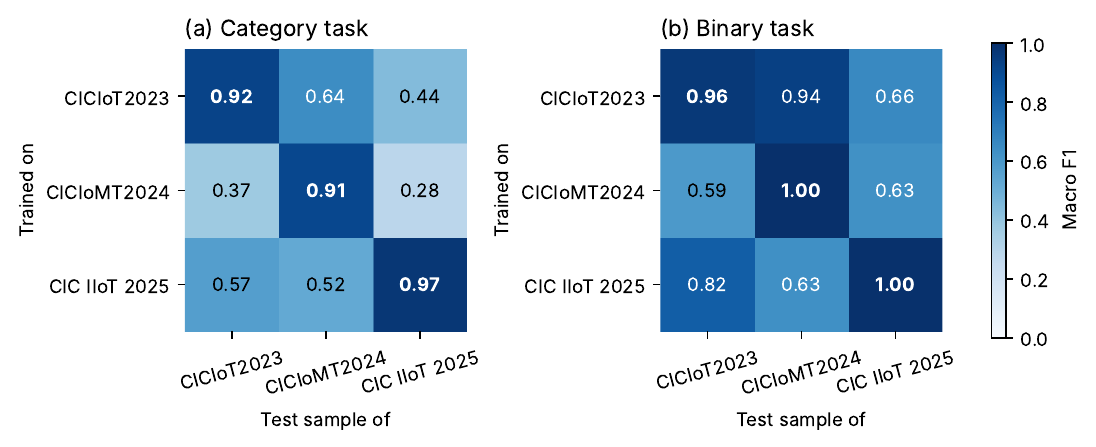}
\caption{Cross-testbed transfer in the first study: category macro F1 of the local MLP trained on one testbed (rows) and scored on the test sample of each testbed (columns), mean over draws 0--2, round 40. (a) Category task; (b) binary task. The diagonal is each client's own model.}\label{fig:transfer}
\end{figure}

Local models scored on another client's test sample reach category macro F1 0.28--0.64 for the MLP and 0.35--0.62 for XGBoost, and binary macro F1 0.59--0.94 and 0.60--0.91; the same models score 0.91--0.97 (category) and 0.96--1.00 (binary) on their own test samples (Table~\ref{tab:main_category}, Fig.~\ref{fig:transfer}). The three testbeds differ enough that a site cannot rely on a detector trained elsewhere, which is the situation federation is meant to address; a companion study of the same records finds the same for tree ensembles, whose benign traffic does not transfer between the testbeds~\cite{noura2026idsprism}.

\subsection{Each client's own model is strong on its own test sample}
The local MLP, trained only on the client's own data, is within 0.2 points of the central MLP on CICIoT2023 and better on the two other clients (category: 0.924 against 0.926 on CICIoT2023, 0.906 against 0.860 on CICIoMT2024, 0.970 against 0.954 on CIC IIoT 2025). Pooling three different testbeds into one model of this size already costs accuracy on CICIoMT2024 and CIC IIoT 2025, before any federation. Federated and central training are therefore not an improvement for a client that only needs to detect its own kind of traffic; their value lies in the single model that serves all three clients, as the cross-testbed results show.

\subsection{Federation costs accuracy against central training}
On the category task (Tables~\ref{tab:main_category} and~\ref{tab:paired}), the adaptive server optimisers FedAdam and FedYogi, the most even of the seven aggregations across clients, stay 0.9--1.6 points of macro F1 below the central MLP on every client, a difference whose record-level paired interval excludes zero in every draw. Resampling 60-second windows of each capture piece instead of records, which keeps correlated records together, leaves the difference clear on CICIoT2023 in two of the three draws but on CICIoMT2024 in only one (column W of Table~\ref{tab:paired}). FedAvg is close behind them (1.3--1.8 points). The coordinate-wise median behaves differently on each client: it gains 1.5 points over central training on CICIoMT2024, the smallest testbed, and loses 3.2 points on CICIoT2023, the largest. FedProx loses 8.0 points on CIC IIoT 2025, with a benign FPR of 14.7\%, and FedAdagrad is the weakest aggregation overall.

\begin{table*}[!t]\centering\scriptsize
\caption{Cost of federation against central training in the first study: paired differences of test macro F1. $\Delta$: federated minus central, in points, mean over draws 0--2 (negative: the federated model is worse). R and W: in how many of the three draws the 95\% paired-bootstrap interval of the difference lies entirely above ($\uparrow$) or below ($\downarrow$) zero, when the test records (R) or 60-second windows of each capture piece (W) are resampled; 0: in no draw. Resampling windows keeps correlated records together and gives wider intervals. The counts are descriptive; the 42 contrasts are not corrected for multiplicity.}\label{tab:paired}
\setlength{\tabcolsep}{4pt}
\begin{tabular}{@{}lrccrccrcc@{}}\toprule
 & \multicolumn{3}{c}{CICIoT2023} & \multicolumn{3}{c}{CICIoMT2024} & \multicolumn{3}{c}{CIC IIoT 2025}\\
\cmidrule(lr){2-4}\cmidrule(lr){5-7}\cmidrule(lr){8-10}
Aggregation & $\Delta$ & R & W & $\Delta$ & R & W & $\Delta$ & R & W\\\midrule
\multicolumn{10}{@{}l}{\emph{Category task}}\\
FedAvg & $-$1.4 & 3$\downarrow$ & 3$\downarrow$ & $-$1.3 & 3$\downarrow$ & 2$\downarrow$ & $-$1.8 & 3$\downarrow$ & 1$\downarrow$ \\
FedAvg-eq & $-$1.8 & 3$\downarrow$ & 3$\downarrow$ & +1.0 & 1$\uparrow$ & 1$\uparrow$ & $-$3.0 & 3$\downarrow$ & 2$\downarrow$ \\
FedProx & $-$1.3 & 3$\downarrow$ & 3$\downarrow$ & $-$1.2 & 2$\downarrow$ & 2$\downarrow$ & $-$8.0 & 3$\downarrow$ & 3$\downarrow$ \\
FedAdam & $-$1.3 & 3$\downarrow$ & 2$\downarrow$ & $-$1.1 & 3$\downarrow$ & 1$\downarrow$ & $-$1.6 & 1$\uparrow$ 2$\downarrow$ & 1$\uparrow$ 2$\downarrow$ \\
FedYogi & $-$1.4 & 3$\downarrow$ & 2$\downarrow$ & $-$0.9 & 3$\downarrow$ & 1$\downarrow$ & $-$1.4 & 1$\uparrow$ 2$\downarrow$ & 1$\uparrow$ 2$\downarrow$ \\
FedAdagrad & $-$2.2 & 3$\downarrow$ & 3$\downarrow$ & $-$3.0 & 3$\downarrow$ & 3$\downarrow$ & $-$4.7 & 3$\downarrow$ & 3$\downarrow$ \\
FedMedian & $-$3.2 & 3$\downarrow$ & 3$\downarrow$ & +1.5 & 2$\uparrow$ & 2$\uparrow$ & $-$0.4 & 1$\uparrow$ 2$\downarrow$ & 0 \\
\midrule
\multicolumn{10}{@{}l}{\emph{Binary task}}\\
FedAvg & $-$0.6 & 3$\downarrow$ & 3$\downarrow$ & 0.0 & 1$\uparrow$ 1$\downarrow$ & 1$\uparrow$ 1$\downarrow$ & $-$2.9 & 3$\downarrow$ & 3$\downarrow$ \\
FedAvg-eq & $-$1.0 & 3$\downarrow$ & 3$\downarrow$ & 0.0 & 2$\uparrow$ & 2$\uparrow$ & $-$3.1 & 3$\downarrow$ & 3$\downarrow$ \\
FedProx & $-$0.9 & 3$\downarrow$ & 3$\downarrow$ & 0.0 & 1$\downarrow$ & 1$\downarrow$ & $-$3.8 & 3$\downarrow$ & 3$\downarrow$ \\
FedAdam & $-$0.8 & 3$\downarrow$ & 3$\downarrow$ & 0.0 & 1$\uparrow$ & 1$\uparrow$ & $-$1.8 & 3$\downarrow$ & 3$\downarrow$ \\
FedYogi & $-$0.8 & 3$\downarrow$ & 3$\downarrow$ & 0.0 & 1$\uparrow$ & 1$\uparrow$ & $-$1.8 & 3$\downarrow$ & 3$\downarrow$ \\
FedAdagrad & $-$1.4 & 3$\downarrow$ & 3$\downarrow$ & 0.0 & 1$\uparrow$ & 1$\uparrow$ & $-$2.7 & 3$\downarrow$ & 3$\downarrow$ \\
FedMedian & $-$1.1 & 3$\downarrow$ & 3$\downarrow$ & +0.1 & 3$\uparrow$ & 3$\uparrow$ & $-$2.6 & 3$\downarrow$ & 3$\downarrow$ \\
\bottomrule\end{tabular}\end{table*}

On the binary task, federated models match the central MLP on CICIoMT2024 (0.998--0.999), lose 0.6--1.4 points on CICIoT2023 and 1.8--3.8 points on CIC IIoT 2025. The cost on CIC IIoT 2025 is mostly false alarms: the central MLP flags 0.9\% of benign test records, the federated models 7.0--13.7\% (FedAdam and FedYogi the lowest). An operator would see these false alarms long before the loss of macro F1.

\subsection{Performance against rounds}
\begin{figure*}[!t]
\centering
\includegraphics[width=\textwidth]{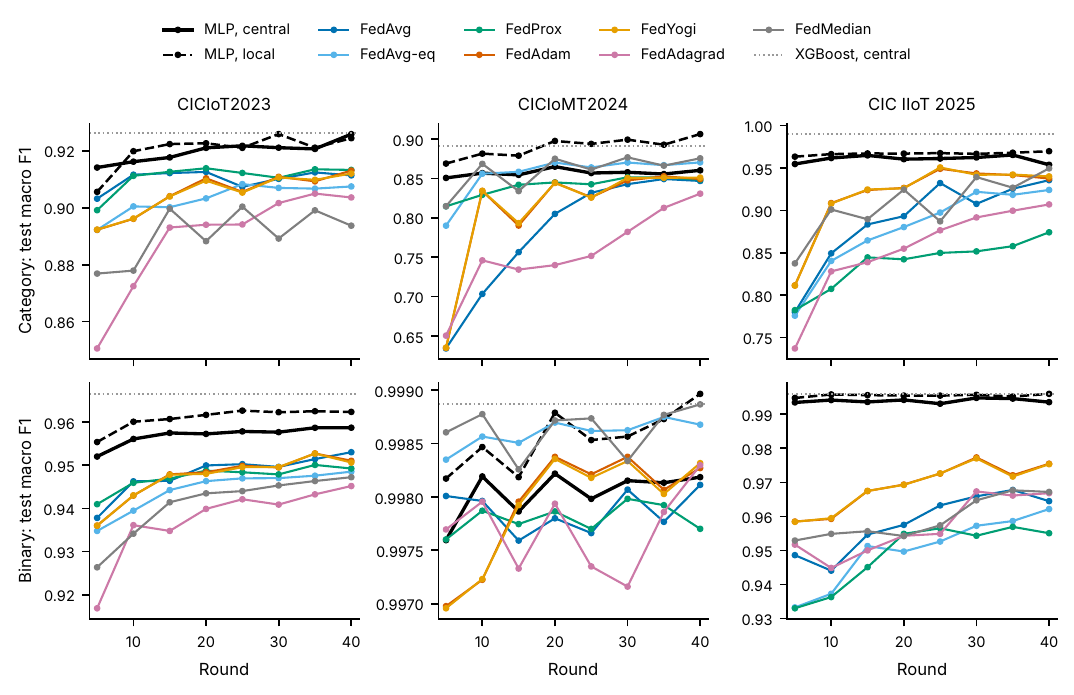}
\caption{Test macro F1 against round, mean over draws 0--2: central and local MLP (black), the seven aggregations (colours) and the central XGBoost (dotted). Top: category task; bottom: binary task. Scored every five rounds. FedAdam and FedYogi nearly coincide.}\label{fig:rounds}
\end{figure*}

\begin{figure*}[!t]
\centering
\includegraphics[width=\textwidth]{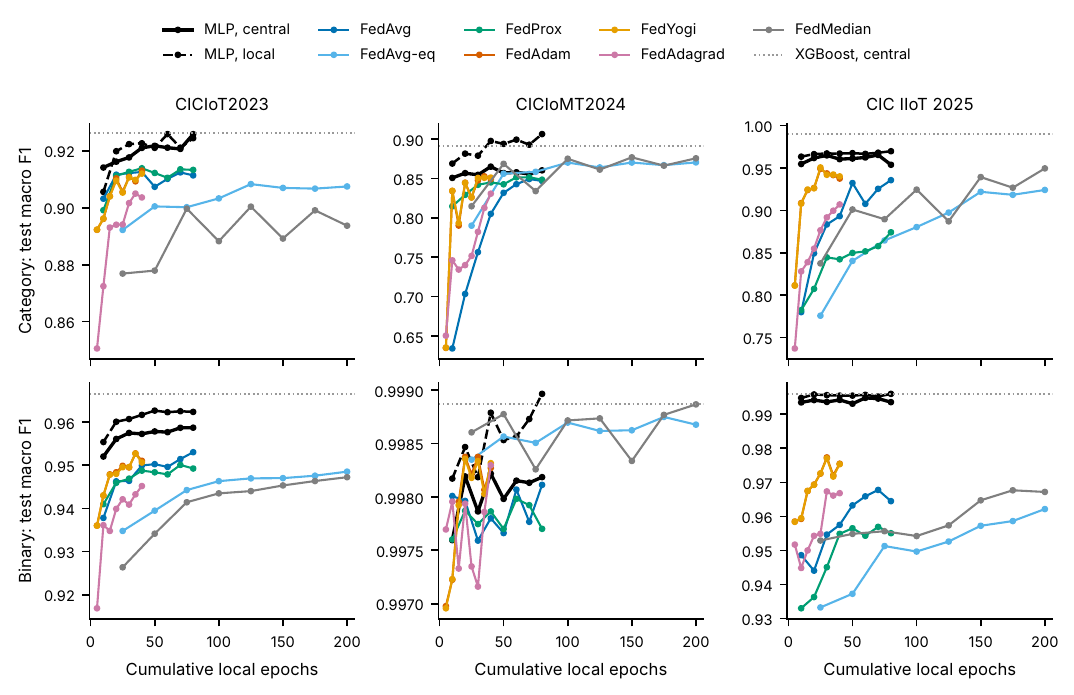}
\caption{The curves of Fig.~\ref{fig:rounds} against cumulative local epochs (rounds $\times$ local epochs per round; two per round for central and local training), which compares the aggregations at equal cumulative local epochs.}\label{fig:epochs}
\end{figure*}

Figure~\ref{fig:rounds} shows macro F1 against round. Central and local training are close to their final level after 10--15 rounds. The adaptive server optimisers start low on CICIoMT2024 and climb fast, FedAvg and FedProx rise steadily, and on CIC IIoT 2025 most federated curves are still rising at round 40 (Section~\ref{sec:long}). FedMedian fluctuates from one evaluation to the next on CICIoT2023. Because the aggregations use one, two or five local epochs per round, Fig.~\ref{fig:epochs} plots the same curves against cumulative local epochs: at equal cumulative local epochs the adaptive optimisers, with one local epoch per round, reach a given level with the fewest epochs; epochs are a proxy, not measured computation.


\subsection{A longer schedule}\label{sec:long}
\begin{figure*}[t]\centering
\includegraphics[width=\textwidth]{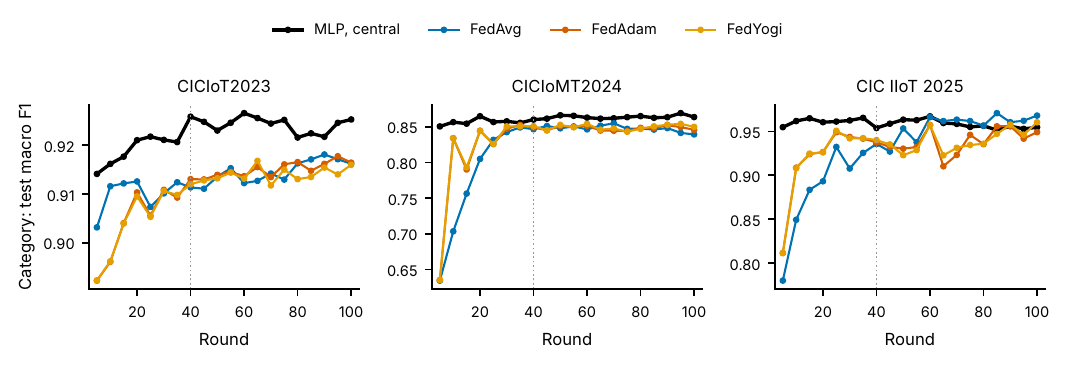}
\caption{Category test macro F1 against round for the longer schedule, mean over draws 0--2: central MLP (black) and FedAvg, FedAdam and FedYogi; scored every five rounds. The dotted line marks round 40, the end of the schedule of Fig.~\ref{fig:rounds} and Table~\ref{tab:main_category}.}\label{fig:long}
\end{figure*}

To test whether the gap to central training is a matter of training length, FedAvg, FedAdam and FedYogi were run for 100 rounds on the category task, with central training on the same schedule and all other settings unchanged (Table~\ref{tab:long}, Fig.~\ref{fig:long}); round 40 of this run reproduces Table~\ref{tab:main_category} exactly. The answer differs by client. On CIC IIoT 2025, where the curves were still rising, the federated models keep improving and central training does not: at round 100 FedAvg is 1.3 points above central training and FedYogi 0.6 points, with FedAvg's benign false-positive rate (1.84\%) at the central level (1.92\%), whereas FedAdam stays 0.6 points below with twice the false alarms. On CICIoT2023 the gap narrows from 1.3--1.4 to 0.9 points for all three aggregations. On CICIoMT2024 it widens, from 0.9--1.3 to 1.4--2.4 points, because central training gains slightly while FedAvg and FedAdam lose. Averaged over the clients, FedYogi and FedAvg end within 0.6--0.7 points of central training (macro F1 0.909 and 0.908 against 0.915) and FedAdam 1.1 points below. The curves are not monotone: central training on CIC IIoT 2025 peaks at round 60 (0.967) and ends at 0.955, and the best round of a run, read off the test curves after the fact and not used to select any model, lies anywhere between 35 and 100, so a comparison at a single fixed round can move by about a point. The cost of federation in Section~\ref{sec:results} is therefore partly a cost of the 40-round schedule for FedAvg and FedYogi; FedAdam stays below central training on every client, and what remains after 100 rounds is concentrated on the medical client.

\begin{table}[t]\centering\small
\caption{Longer schedule, category task: test macro F1 and benign false-positive rate (FPR) at round 40 and round 100, mean $\pm$ s.d.\ over draws 0--2, with the difference to central training at the same round ($\Delta$, points of macro F1) and the round of the best mean macro F1 among the 20 evaluations. Same settings as Table~\ref{tab:main_category}; round 40 reproduces it exactly. Shaded rows: blue, best of each group (by macro F1 at round 100, per client).}\label{tab:long}
\setlength{\tabcolsep}{3.5pt}
\resizebox{\textwidth}{!}{\begin{tabular}{llcrcrcr}\toprule
 & & \multicolumn{2}{c}{Round 40} & \multicolumn{2}{c}{Round 100} & & \\\cmidrule(lr){3-4}\cmidrule(lr){5-6}
Client & Model & Macro F1 & $\Delta$ & Macro F1 & $\Delta$ & FPR (\%), r.~100 & Best round\\\midrule
\rowcolor{bestgrp}CICIoT2023 & MLP, central & 0.926$\pm$0.002 & -- & 0.925$\pm$0.006 & -- & 3.49$\pm$0.30 & 60\\
 & FedAvg & 0.911$\pm$0.002 & $-$1.4 & 0.916$\pm$0.003 & $-$0.9 & 1.30$\pm$0.13 & 90\\
 & FedAdam & 0.913$\pm$0.007 & $-$1.3 & 0.916$\pm$0.006 & $-$0.9 & 1.40$\pm$0.13 & 95\\
 & FedYogi & 0.912$\pm$0.007 & $-$1.4 & 0.916$\pm$0.005 & $-$0.9 & 1.38$\pm$0.16 & 65\\
\midrule
\rowcolor{bestgrp}CICIoMT2024 & MLP, central & 0.860$\pm$0.008 & -- & 0.864$\pm$0.005 & -- & 0.61$\pm$0.04 & 95\\
 & FedAvg & 0.847$\pm$0.003 & $-$1.3 & 0.839$\pm$0.005 & $-$2.4 & 0.58$\pm$0.09 & 70\\
 & FedAdam & 0.849$\pm$0.007 & $-$1.1 & 0.846$\pm$0.012 & $-$1.8 & 0.71$\pm$0.21 & 35\\
 & FedYogi & 0.851$\pm$0.005 & $-$0.9 & 0.850$\pm$0.009 & $-$1.4 & 0.68$\pm$0.15 & 95\\
\midrule
CIC IIoT 2025 & MLP, central & 0.954$\pm$0.019 & -- & 0.955$\pm$0.017 & -- & 1.92$\pm$0.65 & 60\\
\rowcolor{bestgrp} & FedAvg & 0.936$\pm$0.024 & $-$1.8 & 0.968$\pm$0.007 & +1.3 & 1.84$\pm$1.30 & 85\\
 & FedAdam & 0.938$\pm$0.028 & $-$1.6 & 0.949$\pm$0.003 & $-$0.6 & 4.05$\pm$1.20 & 60\\
 & FedYogi & 0.940$\pm$0.027 & $-$1.4 & 0.960$\pm$0.012 & +0.6 & 3.65$\pm$2.28 & 100\\
\bottomrule\end{tabular}}\end{table}

\subsection{Distillation from boosting teachers}\label{sec:kd}
In central training, distillation from the LightGBM teacher adds 1.3 points of category macro F1 on CIC IIoT 2025 and changes the other clients by at most 0.2 points. In federated training its effect depends on the aggregation and the client (paired differences computed as for Table~\ref{tab:paired}, not tabulated): on the category task it adds 0.6--0.9 points for FedAdam and FedYogi on CICIoMT2024 but removes 1.2--4.2 points on CIC IIoT 2025 for FedAvg, FedAvg-eq, FedAdam, FedYogi and FedMedian, while FedAdagrad gains 2.1 points there. Over the 21 pairs of aggregation and client of the category task, the distilled model is better in 11 and the mean change is $-0.4$ points; the record-level paired interval lies above zero in 24 of the 63 draws and below zero in 25, and resampling 60-second windows leaves only 37\% of the category draws, against 78\% over records, with an interval that excludes zero. On the binary task it gives small gains on CIC IIoT 2025 (0.1--1.3 points for every aggregation, with lower false-positive rates) and none on the two other clients (mean change $+0.2$ points; above zero in 29 draws, below in 14). The teachers themselves remain the strongest models (Tables~\ref{tab:main_category} and~\ref{tab:main_binary}), so distillation transfers only part of their accuracy into the averaged network, and it is no general improvement.

\section{Second study: six clients, eighteen aggregations and poisoning}\label{sec:v3}
The second study uses six clients in the 4:1:1 configuration (Fig.~\ref{fig:scheme}b) and 100 rounds. It compares eighteen mean-based, Byzantine-robust and personalised aggregations per testbed and for the worst testbed, then examines fine-tuning the global model on each client, a per-client false-alarm threshold, the cost in communication and computation, and poisoning by one client.

\subsection{Aggregations without attack}
This subsection compares the eighteen aggregations without any attacker, first on average and then per testbed.

\begin{table*}[!t]\centering\scriptsize
\caption{Category task, six clients (CICIoT2023 dealt out to four clients, scored as their mean): test macro F1 and benign false-positive rate after round 100, mean $\pm$ s.d.\ over draws 0--2, and macro F1 averaged over the three testbeds and of the worst testbed (per draw, then averaged). Personalised methods are scored with each client's own model. Shaded rows: green, best of the table; blue, best of each group (by mean macro F1 over the testbeds).}\label{tab:v3_category}
\setlength{\tabcolsep}{2.5pt}
\begin{tabular}{@{}lcccccccc@{}}\toprule
Model & \multicolumn{2}{c}{CICIoT2023} & \multicolumn{2}{c}{CICIoMT2024} & \multicolumn{2}{c}{CIC IIoT 2025} & \multicolumn{2}{c}{Macro F1}\\
\cmidrule(lr){2-3}\cmidrule(lr){4-5}\cmidrule(lr){6-7}\cmidrule(lr){8-9}
 & Macro F1 & FPR (\%) & Macro F1 & FPR (\%) & Macro F1 & FPR (\%) & Mean & Worst\\\midrule
\rowcolor{bestall}XGBoost, central & 0.925$\pm$0.000 & 1.7$\pm$0.1 & 0.883$\pm$0.002 & 0.5$\pm$0.0 & 0.989$\pm$0.002 & 0.7$\pm$0.1 & 0.932 & 0.883 \\
MLP, central & 0.923$\pm$0.007 & 3.3$\pm$0.3 & 0.866$\pm$0.005 & 0.6$\pm$0.1 & 0.956$\pm$0.022 & 1.8$\pm$0.3 & 0.915 & 0.866 \\
MLP, local & 0.916$\pm$0.003 & 4.6$\pm$0.3 & 0.901$\pm$0.006 & 0.3$\pm$0.0 & 0.972$\pm$0.001 & 0.9$\pm$0.4 & 0.929 & 0.901 \\
\midrule\multicolumn{9}{@{}l}{\emph{Mean-based}}\\
\rowcolor{bestgrp}FedAvg & 0.912$\pm$0.001 & 1.3$\pm$0.2 & 0.861$\pm$0.006 & 0.6$\pm$0.1 & 0.954$\pm$0.010 & 4.0$\pm$2.5 & 0.909 & 0.861 \\
FedProx & 0.918$\pm$0.006 & 1.5$\pm$0.1 & 0.855$\pm$0.003 & 0.7$\pm$0.0 & 0.906$\pm$0.020 & 14.8$\pm$1.7 & 0.893 & 0.855 \\
FedAdam & 0.901$\pm$0.006 & 1.5$\pm$0.1 & 0.837$\pm$0.009 & 0.5$\pm$0.1 & 0.964$\pm$0.001 & 2.5$\pm$0.7 & 0.901 & 0.837 \\
FedYogi & 0.899$\pm$0.006 & 1.5$\pm$0.2 & 0.841$\pm$0.013 & 0.6$\pm$0.1 & 0.964$\pm$0.001 & 3.0$\pm$0.4 & 0.901 & 0.841 \\
FedAvgM & 0.905$\pm$0.006 & 1.4$\pm$0.1 & 0.700$\pm$0.023 & 0.5$\pm$0.1 & 0.952$\pm$0.018 & 3.5$\pm$0.7 & 0.852 & 0.700 \\
FedNova & 0.922$\pm$0.002 & 1.8$\pm$0.1 & 0.841$\pm$0.006 & 0.7$\pm$0.1 & 0.886$\pm$0.025 & 12.0$\pm$1.5 & 0.883 & 0.841 \\
FedDyn & 0.927$\pm$0.005 & 2.7$\pm$0.1 & 0.849$\pm$0.007 & 1.0$\pm$0.2 & 0.887$\pm$0.027 & 16.5$\pm$3.3 & 0.888 & 0.849 \\
MOON & 0.910$\pm$0.004 & 2.1$\pm$0.2 & 0.846$\pm$0.005 & 0.9$\pm$0.1 & 0.936$\pm$0.013 & 7.6$\pm$2.5 & 0.897 & 0.846 \\
\midrule\multicolumn{9}{@{}l}{\emph{Robust}}\\
FedMedian & 0.929$\pm$0.003 & 2.5$\pm$0.1 & 0.820$\pm$0.011 & 0.9$\pm$0.0 & 0.837$\pm$0.018 & 14.8$\pm$1.2 & 0.862 & 0.818 \\
Trimmed mean & 0.929$\pm$0.003 & 2.1$\pm$0.1 & 0.845$\pm$0.001 & 0.8$\pm$0.1 & 0.866$\pm$0.030 & 12.7$\pm$0.9 & 0.880 & 0.844 \\
Krum & 0.920$\pm$0.001 & 4.5$\pm$0.6 & 0.505$\pm$0.056 & 63.3$\pm$23.4 & 0.430$\pm$0.019 & 59.7$\pm$2.0 & 0.618 & 0.430 \\
Multi-Krum & 0.923$\pm$0.003 & 2.1$\pm$0.2 & 0.845$\pm$0.009 & 0.8$\pm$0.1 & 0.487$\pm$0.003 & 28.6$\pm$0.7 & 0.752 & 0.487 \\
Geometric median & 0.911$\pm$0.004 & 1.6$\pm$0.4 & 0.821$\pm$0.010 & 0.6$\pm$0.1 & 0.967$\pm$0.005 & 1.9$\pm$1.2 & 0.900 & 0.821 \\
Centred clipping & 0.923$\pm$0.004 & 2.1$\pm$0.1 & 0.836$\pm$0.002 & 1.0$\pm$0.1 & 0.862$\pm$0.030 & 17.6$\pm$1.0 & 0.874 & 0.836 \\
\rowcolor{bestgrp}Norm clipping & 0.915$\pm$0.006 & 1.6$\pm$0.3 & 0.848$\pm$0.005 & 0.7$\pm$0.2 & 0.948$\pm$0.005 & 5.8$\pm$1.5 & 0.903 & 0.848 \\
\midrule\multicolumn{9}{@{}l}{\emph{Personalised}}\\
\rowcolor{bestgrp}FedPer & 0.922$\pm$0.001 & 2.2$\pm$0.1 & 0.878$\pm$0.013 & 0.4$\pm$0.2 & 0.989$\pm$0.003 & 0.4$\pm$0.0 & 0.930 & 0.878 \\
FedRep & 0.916$\pm$0.001 & 2.6$\pm$0.1 & 0.862$\pm$0.020 & 0.4$\pm$0.2 & 0.980$\pm$0.007 & 0.4$\pm$0.2 & 0.919 & 0.862 \\
Ditto & 0.916$\pm$0.008 & 2.2$\pm$0.1 & 0.867$\pm$0.006 & 0.6$\pm$0.1 & 0.971$\pm$0.022 & 0.4$\pm$0.1 & 0.918 & 0.867 \\
\bottomrule\end{tabular}\end{table*}

\begin{table*}[!t]\centering\scriptsize
\caption{Binary task, six clients (CICIoT2023 dealt out to four clients, scored as their mean): test macro F1 and benign false-positive rate after round 100, mean $\pm$ s.d.\ over draws 0--2, and macro F1 averaged over the three testbeds and of the worst testbed (per draw, then averaged). Personalised methods are scored with each client's own model. $^{\dagger}$Draws 0--1 only (draw 2 was cut by the session's time limit). Shaded rows: green, best of the table; blue, best of each group (by mean macro F1 over the testbeds).}\label{tab:v3_binary}
\setlength{\tabcolsep}{2.5pt}
\begin{tabular}{@{}lcccccccc@{}}\toprule
Model & \multicolumn{2}{c}{CICIoT2023} & \multicolumn{2}{c}{CICIoMT2024} & \multicolumn{2}{c}{CIC IIoT 2025} & \multicolumn{2}{c}{Macro F1}\\
\cmidrule(lr){2-3}\cmidrule(lr){4-5}\cmidrule(lr){6-7}\cmidrule(lr){8-9}
 & Macro F1 & FPR (\%) & Macro F1 & FPR (\%) & Macro F1 & FPR (\%) & Mean & Worst\\\midrule
\rowcolor{bestall}XGBoost, central & 0.967$\pm$0.001 & 0.9$\pm$0.0 & 0.999$\pm$0.000 & 0.2$\pm$0.0 & 0.996$\pm$0.000 & 0.3$\pm$0.0 & 0.987 & 0.967 \\
MLP, central & 0.960$\pm$0.001 & 2.1$\pm$0.2 & 0.998$\pm$0.000 & 0.3$\pm$0.1 & 0.994$\pm$0.000 & 0.8$\pm$0.2 & 0.984 & 0.960 \\
MLP, local & 0.958$\pm$0.001 & 3.5$\pm$0.1 & 0.999$\pm$0.000 & 0.1$\pm$0.0 & 0.996$\pm$0.000 & 0.3$\pm$0.1 & 0.984 & 0.958 \\
\midrule\multicolumn{9}{@{}l}{\emph{Mean-based}}\\
FedAvg & 0.951$\pm$0.001 & 1.0$\pm$0.1 & 0.999$\pm$0.000 & 0.3$\pm$0.1 & 0.974$\pm$0.006 & 7.9$\pm$2.1 & 0.974 & 0.951 \\
FedProx & 0.953$\pm$0.000 & 0.9$\pm$0.1 & 0.998$\pm$0.000 & 0.4$\pm$0.1 & 0.960$\pm$0.003 & 12.4$\pm$1.0 & 0.970 & 0.953 \\
FedAdam & 0.947$\pm$0.001 & 1.3$\pm$0.1 & 0.998$\pm$0.000 & 0.3$\pm$0.1 & 0.988$\pm$0.004 & 3.0$\pm$1.3 & 0.978 & 0.947 \\
FedYogi & 0.948$\pm$0.001 & 1.3$\pm$0.1 & 0.998$\pm$0.000 & 0.3$\pm$0.1 & 0.989$\pm$0.004 & 2.5$\pm$1.3 & 0.978 & 0.948 \\
\rowcolor{bestgrp}FedAvgM & 0.952$\pm$0.001 & 1.2$\pm$0.3 & 0.998$\pm$0.000 & 0.3$\pm$0.1 & 0.986$\pm$0.002 & 3.8$\pm$0.7 & 0.979 & 0.952 \\
FedNova & 0.957$\pm$0.001 & 0.9$\pm$0.1 & 0.998$\pm$0.000 & 0.5$\pm$0.1 & 0.950$\pm$0.007 & 15.3$\pm$2.1 & 0.968 & 0.950 \\
FedDyn & 0.959$\pm$0.001 & 1.7$\pm$0.0 & 0.997$\pm$0.000 & 0.6$\pm$0.1 & 0.956$\pm$0.007 & 14.0$\pm$2.0 & 0.970 & 0.954 \\
MOON & 0.949$\pm$0.001 & 0.9$\pm$0.0 & 0.999$\pm$0.000 & 0.2$\pm$0.0 & 0.968$\pm$0.007 & 10.1$\pm$2.2 & 0.972 & 0.949 \\
\midrule\multicolumn{9}{@{}l}{\emph{Robust}}\\
FedMedian & 0.960$\pm$0.002 & 1.2$\pm$0.1 & 0.997$\pm$0.000 & 0.6$\pm$0.0 & 0.944$\pm$0.003 & 17.0$\pm$1.1 & 0.967 & 0.944 \\
Trimmed mean & 0.958$\pm$0.001 & 1.0$\pm$0.1 & 0.998$\pm$0.000 & 0.6$\pm$0.1 & 0.942$\pm$0.002 & 17.9$\pm$0.5 & 0.966 & 0.942 \\
Krum & 0.958$\pm$0.002 & 2.4$\pm$0.1 & 0.716$\pm$0.212 & 57.0$\pm$40.3 & 0.708$\pm$0.005 & 61.6$\pm$1.3 & 0.794 & 0.634 \\
Multi-Krum & 0.958$\pm$0.000 & 1.0$\pm$0.0 & 0.998$\pm$0.000 & 0.5$\pm$0.0 & 0.817$\pm$0.026 & 33.6$\pm$9.2 & 0.924 & 0.817 \\
\rowcolor{bestgrp}Geometric median & 0.951$\pm$0.001 & 1.1$\pm$0.0 & 0.998$\pm$0.000 & 0.3$\pm$0.0 & 0.977$\pm$0.008 & 6.9$\pm$2.8 & 0.975 & 0.951 \\
Centred clipping & 0.958$\pm$0.001 & 1.0$\pm$0.1 & 0.998$\pm$0.000 & 0.6$\pm$0.0 & 0.941$\pm$0.004 & 18.1$\pm$1.2 & 0.965 & 0.941 \\
Norm clipping & 0.953$\pm$0.001 & 0.9$\pm$0.1 & 0.998$\pm$0.000 & 0.4$\pm$0.1 & 0.965$\pm$0.004 & 10.8$\pm$1.3 & 0.972 & 0.953 \\
\midrule\multicolumn{9}{@{}l}{\emph{Personalised}}\\
FedPer & 0.955$\pm$0.002 & 1.1$\pm$0.2 & 0.999$\pm$0.000 & 0.3$\pm$0.0 & 0.990$\pm$0.003 & 2.6$\pm$1.2 & 0.981 & 0.955 \\
\rowcolor{bestgrp}FedRep$^{\dagger}$ & 0.957$\pm$0.000 & 1.8$\pm$0.3 & 0.999$\pm$0.000 & 0.2$\pm$0.1 & 0.996$\pm$0.000 & 0.4$\pm$0.0 & 0.984 & 0.957 \\
Ditto$^{\dagger}$ & 0.955$\pm$0.000 & 1.1$\pm$0.0 & 0.999$\pm$0.000 & 0.2$\pm$0.0 & 0.996$\pm$0.000 & 0.2$\pm$0.0 & 0.983 & 0.955 \\
\bottomrule\end{tabular}\end{table*}

With six clients and 100 rounds (Tables~\ref{tab:v3_category} and~\ref{tab:v3_binary}), FedAvg ends 0.6 points of category macro F1 below central training averaged over the testbeds (0.909 against 0.915), close to the first study's longer schedule. No mean-based aggregation beats it on average: FedAdam and FedYogi gain on CIC IIoT 2025 (0.964 against 0.954) and lose on the two other testbeds; FedNova, FedDyn and FedProx lose 5--7 points on CIC IIoT 2025 with benign false-positive rates of 12--17\%; FedAvgM fails on CICIoMT2024 (0.700). In binary detection FedAvgM, FedYogi and FedAdam reach a mean macro F1 of 0.978--0.979, but every mean-based aggregation leaves CIC IIoT 2025 with a benign false-positive rate of 2.5--15\%.

The robust aggregations are built to ignore a client whose update lies far from the others. Without any attacker, that client is the industrial one, whose traffic differs most from the rest. Krum, which keeps a single update, and Multi-Krum, which drops one, fall to category macro F1 0.43 and 0.49 on CIC IIoT 2025 with benign false-positive rates of 60\% and 29\%; Krum also fails on CICIoMT2024. The coordinate-wise median, the trimmed mean and centred clipping lose 9--12 points on CIC IIoT 2025, while they match or beat FedAvg on CICIoT2023, whose four clients form the majority. The geometric median and norm clipping, which bound the weight of distant updates instead of discarding them, stay within 0.6--0.9 points of FedAvg on average and keep the industrial client: the geometric median scores 0.967 on CIC IIoT 2025 with a benign false-positive rate of 1.9\% (FedAvg 0.954 and 4.0\%), norm clipping 0.948 and 5.8\%.

The personalised methods do best on average. FedPer, which keeps the last layer on each client, reaches category macro F1 0.930 averaged over the testbeds, 1.5 points above central training and level with the average of the clients' own models (0.929), and its false-positive rate on CIC IIoT 2025 is 0.4\%. FedRep and Ditto follow (0.919 and 0.918). In binary detection FedRep and Ditto reach the macro F1 of central and local training (0.983--0.984), with benign false-positive rates on CIC IIoT 2025 of 0.2--0.4\%, at the level of local training (0.3\%).

\begin{figure*}[!t]
\centering
\includegraphics[width=\textwidth]{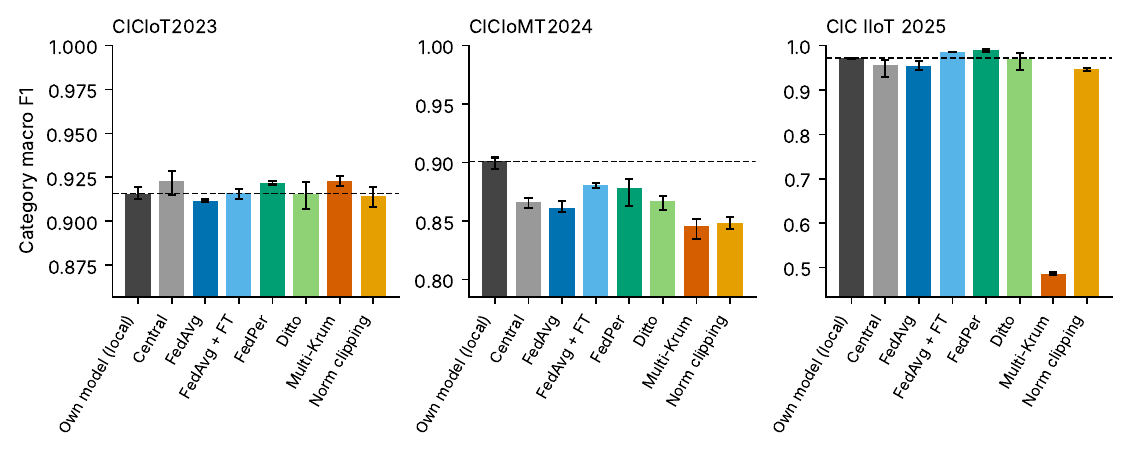}
\caption{Second study, category task: test macro F1 per testbed at round 100 (mean over draws 0--2) of each client's own model, central training, FedAvg with and without one epoch of fine-tuning (FT), the personalised FedPer and Ditto, and two robust rules. Bars: mean; whiskers: range over the draws; the dashed line marks each testbed's own model; the vertical axes differ between panels. CICIoT2023: mean of its four clients.}\label{fig:pertestbed}
\end{figure*}

The average hides opposite effects per testbed (Table~\ref{tab:v3_perclient}, Fig.~\ref{fig:pertestbed}). On the medical client no federated or personalised model reaches that client's own model in the category task: FedPer is 2.3 points below it, FedAvg after fine-tuning 2.0 points, FedAvg 4.0 points and central training 3.5 points, so for CICIoMT2024 the worst testbed of every federated model, sharing costs accuracy. On the industrial client fine-tuning and FedPer gain 1.4--1.8 points over its own model, and on the consumer testbed they are level with it (within 0.6 points). In binary detection FedAvg after one epoch of fine-tuning, FedRep and Ditto equal each testbed's own model within 0.3 points, and so does their worst testbed. Federation with personalisation therefore helps the industrial client, matches the consumer one and costs the medical one on attack categories; it does not give every client the accuracy of its own model.

\begin{table*}[!t]\centering\scriptsize
\caption{Each testbed's own model (local) against the federated, fine-tuned and personalised models, round 100, six clients: macro F1 per testbed with the difference to the local model in points, the mean over the testbeds and the worst testbed (per draw, then averaged). Mean over draws 0--2; $^{\dagger}$draws 0--1. Shaded rows: blue, best of each group (by mean macro F1 over the testbeds, per task).}\label{tab:v3_perclient}
\setlength{\tabcolsep}{4pt}
\begin{tabular}{@{}lccccc@{}}\toprule
Model & CICIoT2023 & CICIoMT2024 & CIC IIoT 2025 & Mean & Worst\\
\midrule\multicolumn{6}{@{}l}{\emph{Category}}\\
MLP, local & 0.916 & 0.901 & 0.972 & 0.929 & 0.901 \\
MLP, central & 0.923 (+0.7) & 0.866 (-3.5) & 0.956 (-1.6) & 0.915 & 0.866 \\
FedAvg & 0.912 (-0.4) & 0.861 (-4.0) & 0.954 (-1.8) & 0.909 & 0.861 \\
FedAvg + FT (1 epoch) & 0.916 (+0.1) & 0.881 (-2.0) & 0.986 (+1.4) & 0.928 & 0.881 \\
FedYogi + FT (1 epoch) & 0.903 (-1.2) & 0.874 (-2.7) & 0.989 (+1.7) & 0.922 & 0.874 \\
\rowcolor{bestgrp}FedPer & 0.922 (+0.6) & 0.878 (-2.3) & 0.989 (+1.8) & 0.930 & 0.878 \\
FedRep & 0.916 (-0.0) & 0.862 (-3.9) & 0.980 (+0.8) & 0.919 & 0.862 \\
Ditto & 0.916 (+0.0) & 0.867 (-3.4) & 0.971 (-0.1) & 0.918 & 0.867 \\
\midrule\multicolumn{6}{@{}l}{\emph{Binary}}\\
\rowcolor{bestgrp}MLP, local & 0.958 & 0.999 & 0.996 & 0.984 & 0.958 \\
\rowcolor{bestgrp}MLP, central & 0.960 (+0.2) & 0.998 (-0.1) & 0.994 (-0.2) & 0.984 & 0.960 \\
FedAvg & 0.951 (-0.7) & 0.999 (-0.0) & 0.974 (-2.2) & 0.974 & 0.951 \\
\rowcolor{bestgrp}FedAvg + FT (1 epoch) & 0.958 (-0.0) & 0.999 (-0.0) & 0.996 (+0.0) & 0.984 & 0.958 \\
FedYogi + FT (1 epoch) & 0.954 (-0.4) & 0.999 (-0.0) & 0.997 (+0.0) & 0.983 & 0.954 \\
FedPer & 0.955 (-0.3) & 0.999 (-0.0) & 0.990 (-0.6) & 0.981 & 0.955 \\
\rowcolor{bestgrp}FedRep$^{\dagger}$ & 0.957 (-0.1) & 0.999 (-0.0) & 0.996 (-0.0) & 0.984 & 0.957 \\
Ditto$^{\dagger}$ & 0.955 (-0.3) & 0.999 (-0.0) & 0.996 (-0.0) & 0.983 & 0.955 \\
\bottomrule\end{tabular}\end{table*}

\subsection{Fine-tuning the global model on each client}
A single epoch of fine-tuning on the client's own round sample improves every global model (Table~\ref{tab:v3_personal}): by 1.9--7.2 points of category macro F1 for the mean-based aggregations and 2.3--28.9 points for the robust ones, the largest gains repairing the clients that Krum and Multi-Krum discard. After fine-tuning, FedAvg reaches 0.928 in the category task (0.909 before), within 0.2 points of FedPer. The variant that distils the global model's outputs during fine-tuning (FT+KD) is no better: it is below plain fine-tuning for 12 of the 15 aggregations in the category task and for all 15 in the binary task, by 0.3 points in the median. Keeping the fine-tuned copy close to the global model holds back exactly the adaptation that makes fine-tuning useful.

\begin{table}[!t]\centering\scriptsize
\caption{Personalisation of the global model at round 100: macro F1 of the global model averaged over the three testbeds, and the change (points) when each client fine-tunes a copy for one epoch on its round sample (FT), or does the same with half of the loss distilled from the global model's outputs (FT+KD, $\alpha=0.5$, $T=2$). Mean over draws 0--2. Shaded rows: green, best of the table; blue, best of each group (by category macro F1 after fine-tuning).}\label{tab:v3_personal}
\setlength{\tabcolsep}{3pt}
\begin{tabular}{@{}lrrrrrr@{}}\toprule
 & \multicolumn{3}{c}{Category} & \multicolumn{3}{c}{Binary}\\
\cmidrule(lr){2-4}\cmidrule(lr){5-7}
Aggregation & Global & FT & FT+KD & Global & FT & FT+KD\\
\midrule\multicolumn{7}{@{}l}{\emph{Mean-based}}\\
\rowcolor{bestgrp}FedAvg & 0.909 & +1.9 & +1.7 & 0.974 & +1.0 & +0.8 \\
FedProx & 0.893 & +3.2 & +3.2 & 0.970 & +1.4 & +1.1 \\
FedAdam & 0.901 & +2.1 & +2.0 & 0.978 & +0.5 & +0.4 \\
FedYogi & 0.901 & +2.1 & +2.1 & 0.978 & +0.5 & +0.3 \\
FedAvgM & 0.852 & +7.2 & +7.2 & 0.979 & +0.6 & +0.4 \\
FedNova & 0.883 & +3.9 & +3.9 & 0.968 & +1.7 & +1.4 \\
FedDyn & 0.888 & +3.6 & +2.8 & 0.970 & +1.4 & +1.1 \\
MOON & 0.897 & +2.4 & +2.6 & 0.972 & +1.3 & +1.1 \\
\midrule\multicolumn{7}{@{}l}{\emph{Robust}}\\
FedMedian & 0.862 & +6.5 & +5.9 & 0.967 & +1.8 & +1.6 \\
Trimmed mean & 0.880 & +4.5 & +3.6 & 0.966 & +1.9 & +1.5 \\
Krum & 0.618 & +28.9 & +24.0 & 0.794 & +18.8 & +11.2 \\
Multi-Krum & 0.752 & +16.7 & +9.9 & 0.924 & +5.9 & +2.4 \\
\rowcolor{bestall}Geometric median & 0.900 & +2.9 & +2.5 & 0.975 & +0.9 & +0.6 \\
Centred clipping & 0.874 & +5.3 & +4.4 & 0.965 & +1.9 & +1.5 \\
Norm clipping & 0.903 & +2.3 & +2.0 & 0.972 & +1.2 & +1.1 \\
\bottomrule\end{tabular}\end{table}

\subsection{False alarms with a calibrated threshold}
For the aggregations whose model separates the industrial client's records, the high benign false-positive rates on CIC IIoT 2025 come from the default threshold of 0.5 rather than from a lack of separation. When each client sets its own threshold so that 1\% of the benign records of its validation hold-out raise an alert (Table~\ref{tab:v3_calib}), FedAvg's rate on CIC IIoT 2025 falls from 7.9\% to 1.4\% and its macro F1 rises from 0.974 to 0.991, with missed attacks of 0.22\%; FedAdam, FedYogi, FedAvgM, the geometric median and norm clipping reach 0.990--0.992 in the same way. A 1\% target on validation records is not a guarantee of the rate in deployment, and calibration does not repair aggregations whose model separates the industrial client's records poorly: FedProx and FedMedian miss 1.5--2.4\% of attacks at the calibrated threshold, and Multi-Krum, whose model never learned that client, misses nearly all of them.

\begin{table}[!t]\centering\scriptsize
\caption{Binary task, CIC IIoT 2025, round 100: benign false-positive rate, missed attacks and macro F1 at the default threshold (0.5) and at a threshold set by the client so that 1\% of the benign records of its own validation hold-out (training period) raise an alert. Mean over draws 0--2. Shaded rows: green, best of the table (by macro F1 at the calibrated threshold).}\label{tab:v3_calib}
\setlength{\tabcolsep}{3pt}
\begin{tabular}{@{}lrrrrrr@{}}\toprule
 & \multicolumn{3}{c}{Threshold 0.5} & \multicolumn{3}{c}{Calibrated}\\
\cmidrule(lr){2-4}\cmidrule(lr){5-7}
Model & FPR (\%) & Missed (\%) & Macro F1 & FPR (\%) & Missed (\%) & Macro F1\\\midrule
MLP, central & 0.8 & 0.13 & 0.994 & 1.3 & 0.11 & 0.994 \\
\rowcolor{bestall}MLP, local & 0.3 & 0.11 & 0.996 & 1.5 & 0.05 & 0.995 \\
FedAvg & 7.9 & 0.13 & 0.974 & 1.4 & 0.22 & 0.991 \\
FedAdam & 3.0 & 0.15 & 0.988 & 1.3 & 0.17 & 0.992 \\
FedYogi & 2.5 & 0.15 & 0.989 & 1.3 & 0.17 & 0.992 \\
FedAvgM & 3.8 & 0.13 & 0.986 & 1.5 & 0.16 & 0.992 \\
FedProx & 12.4 & 0.14 & 0.960 & 1.2 & 1.53 & 0.963 \\
FedMedian & 17.0 & 0.21 & 0.944 & 1.7 & 2.41 & 0.940 \\
Geometric median & 6.9 & 0.12 & 0.977 & 1.3 & 0.23 & 0.991 \\
Norm clipping & 10.8 & 0.13 & 0.965 & 1.3 & 0.25 & 0.990 \\
Multi-Krum & 33.6 & 3.46 & 0.817 & 0.9 & 99.91 & 0.091 \\
\bottomrule\end{tabular}\end{table}

\subsection{Communication and computation}
Federation trades records for repeated weights (Table~\ref{tab:v3_comm}). The MLP has 191,453 parameters; with six clients that download and upload them every round, 100 rounds exchange 0.92\,GB, and FedPer and FedRep, which keep the 2,070 weights of the last layer on each client, 0.91\,GB. Shipping the clients' training pools (2,110,263 records of 180 inputs, Section~\ref{sec:samples}) to a server once would move 1.52\,GB of inputs; central training ships the records once and needs no further traffic, whereas federation's traffic grows with the number of rounds and equals that volume after about 165 rounds. Scaler sums, labels and protocol overhead are left out of both figures. The client's work differs more than its traffic: with one to five local epochs per round, a client trains for 100 to 500 epochs over its round samples, and Ditto, which trains a personal model beside the global one, for 1,000; local and central training take 200. Epochs are only a proxy for computation: optimiser steps and wall-clock time were not measured. The comparisons in this paper are made at equal rounds, not at equal client work; Fig.~\ref{fig:epochs} gives the first study's curves against client epochs.

\begin{table}[!t]\centering\scriptsize
\caption{Communication and client work in the second study (category task, six clients, 100 rounds): shared parameters, data exchanged by all clients (float32; every client downloads and uploads the shared weights every round; protocol overhead excluded), local epochs per round and each client's training epochs over its round samples in the whole run (Ditto: global and personal model). Central training instead ships the clients' training pools once: 2,110,263 records of 180 float32 inputs, 1.52\,GB.}\label{tab:v3_comm}
\setlength{\tabcolsep}{3pt}
\begin{tabular}{@{}lrrrr@{}}\toprule
Aggregation & Shared param. & GB exchanged & Epochs/round & Client epochs\\\midrule
FedAvg & 191,453 & 0.92 & 2 & 200 \\
FedAdam & 191,453 & 0.92 & 1 & 100 \\
FedYogi & 191,453 & 0.92 & 1 & 100 \\
FedProx & 191,453 & 0.92 & 2 & 200 \\
FedAvgM & 191,453 & 0.92 & 5 & 500 \\
FedNova & 191,453 & 0.92 & 5 & 500 \\
FedDyn & 191,453 & 0.92 & 2 & 200 \\
MOON & 191,453 & 0.92 & 1 & 100 \\
FedMedian & 191,453 & 0.92 & 5 & 500 \\
Trimmed mean & 191,453 & 0.92 & 5 & 500 \\
Krum & 191,453 & 0.92 & 2 & 200 \\
Multi-Krum & 191,453 & 0.92 & 2 & 200 \\
Geometric median & 191,453 & 0.92 & 2 & 200 \\
Centred clipping & 191,453 & 0.92 & 2 & 200 \\
Norm clipping & 191,453 & 0.92 & 2 & 200 \\
FedPer & 189,383 & 0.91 & 5 & 500 \\
FedRep & 189,383 & 0.91 & 5 & 500 \\
Ditto & 191,453 & 0.92 & 5 & 1000 \\
\bottomrule\end{tabular}\end{table}

\subsection{Poisoning by one client}
\begin{figure}[!t]
\centering
\includegraphics[width=\columnwidth]{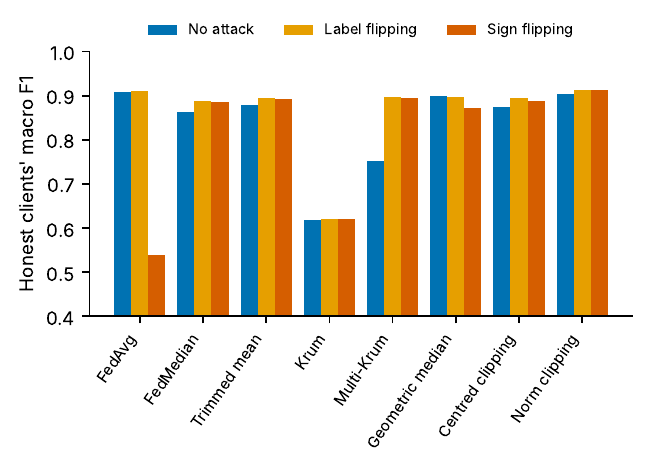}
\caption{Poisoning by one CICIoT2023 client (category task, 100 rounds, draws 0--2): mean test macro F1 of the five honest clients without attack, under label flipping and under sign flipping, per aggregation.}\label{fig:poisoning}
\end{figure}

Table~\ref{tab:poison_category} and Fig.~\ref{fig:poisoning} report the five honest clients when one CICIoT2023 client attacks. Label flipping by one client of six does little: no aggregation loses more than 0.3 points on average, and FedAvg is unchanged (0.910 against 0.909). Sign flipping breaks FedAvg: the honest clients' macro F1 falls from 0.909 to 0.538, by 32--46 points in every draw, with 15\% of attacks missed and a benign false-positive rate of 15\%. The geometric median loses 2.7 points. FedMedian, the trimmed mean, centred clipping, Multi-Krum and norm clipping are not harmed, and they even score higher than without attack (by 0.8--14.2 points), because the update they discard or shrink is now the attacker's instead of the industrial client's: Multi-Krum's macro F1 on CIC IIoT 2025 rises from 0.49 without attack to 0.91 under either attack. Krum selects an honest CICIoT2023 update, with identical results under both attacks, so the attacks do not reach it, but it is as poor as without attack (0.620 against 0.618). Norm clipping is the only aggregation that is close to FedAvg without attack (0.903 against 0.909) and unharmed under sign flipping (0.912).

\begin{table}[!t]\centering\scriptsize
\caption{Poisoning by one of the six clients (category task, round 100): macro F1 of the five other clients, averaged over the three testbeds, without attack, with label flipping (the attacker relabels its attack records benign) and with sign flipping (it sends its update reversed and scaled by 5); $\Delta$: sign flipping minus no attack (points). Right: CIC IIoT 2025 alone. Mean over draws 0--2. Shaded rows: green, best of the table (by mean macro F1 under sign flipping).}\label{tab:poison_category}
\setlength{\tabcolsep}{3pt}
\begin{tabular}{@{}lrrrrrrr@{}}\toprule
 & \multicolumn{4}{c}{Mean of the testbeds} & \multicolumn{3}{c}{CIC IIoT 2025}\\
\cmidrule(lr){2-5}\cmidrule(lr){6-8}
Aggregation & None & Label & Sign & $\Delta$ & None & Label & Sign\\\midrule
FedAvg & 0.909 & 0.910 & 0.538 & -37.1 & 0.954 & 0.972 & 0.633 \\
FedMedian & 0.862 & 0.889 & 0.885 & +2.3 & 0.837 & 0.895 & 0.898 \\
Trimmed mean & 0.880 & 0.895 & 0.893 & +1.3 & 0.866 & 0.903 & 0.920 \\
Krum & 0.618 & 0.620 & 0.620 & +0.2 & 0.430 & 0.432 & 0.432 \\
Multi-Krum & 0.752 & 0.896 & 0.894 & +14.2 & 0.487 & 0.913 & 0.910 \\
Geometric median & 0.900 & 0.897 & 0.873 & -2.7 & 0.967 & 0.982 & 0.989 \\
Centred clipping & 0.874 & 0.895 & 0.889 & +1.5 & 0.862 & 0.917 & 0.902 \\
\rowcolor{bestall}Norm clipping & 0.903 & 0.913 & 0.912 & +0.8 & 0.948 & 0.974 & 0.981 \\
\bottomrule\end{tabular}\end{table}

\section{Third study: open questions of the second study}\label{sec:v4}
The second study leaves five questions open: why the robust rules drop the minority testbeds, whether that is a consequence of the 4:1:1 representation, how much local fine-tuning is needed, whether a site that never took part in training gains from the federation, and whether a site with few records does. A sixth asks whether the conclusions on poisoning hold against attacks crafted to pass robust rules. The runs below use the settings of the second study (MLP, 100 rounds, round samples of 30,000 records) unless stated.

\subsection{Why robust rules drop the minority testbeds}
Table~\ref{tab:v4_select} records, for every round, which updates each rule keeps. Without any attacker, the updates of the medical and industrial clients are longer than those of the four consumer clients under every rule (norms of 6.5--13.7 against 4.5--7.0), because their traffic differs from the majority's. In this run (draw 0), Krum selects one of the four consumer clients in every round and never the medical or industrial one, and Multi-Krum, which keeps all but one update, drops the industrial client in every round. Their models score 0.48--0.49 macro F1 on CIC IIoT 2025, against 0.96 for FedAvg and norm clipping, which keep every update. The coordinate-wise median and the trimmed mean keep every client in name but take each coordinate from the majority, and lose 12 points on the industrial client. One epoch of fine-tuning on the client's own round sample repairs most of the damage (0.96 for Krum and Multi-Krum on CIC IIoT 2025), which shows that the lost information is in the shared model, not in the client's data.

\begin{table*}[!t]\centering\scriptsize
\caption{Why robust rules drop the minority testbeds (category task, six clients in the 4:1:1 split of the second study, no attacker, draw 0, 100 rounds): share of rounds in which the rule keeps a testbed's update (Krum, Multi-Krum; any nonzero weight), the mean norm of its updates, and its test macro F1 at round 100 without and with one epoch of fine-tuning (FT). CICIoT2023: mean of its four clients. Shaded rows: green, best of the table (by mean macro F1 over the testbeds without fine-tuning).}\label{tab:v4_select}
\begin{adjustbox}{max width=\textwidth}
\begin{tabular}{lrrrrrrrrrrrr}
\toprule
 & \multicolumn{4}{c}{CICIoT2023} & \multicolumn{4}{c}{CICIoMT2024} & \multicolumn{4}{c}{CIC IIoT 2025}\\
\cmidrule(lr){2-5}\cmidrule(lr){6-9}\cmidrule(lr){10-13}
Aggregation & Kept (\%) & Norm & F1 & F1, FT & Kept (\%) & Norm & F1 & F1, FT & Kept (\%) & Norm & F1 & F1, FT\\
\midrule
\rowcolor{bestall}FedAvg & 100 & 5.2 & 0.912 & 0.918 & 100 & 7.1 & 0.868 & 0.878 & 100 & 6.5 & 0.964 & 0.989\\
FedMedian & 100 & 7.0 & 0.925 & 0.920 & 100 & 10.4 & 0.826 & 0.884 & 100 & 11.5 & 0.836 & 0.980\\
Trimmed mean & 100 & 6.9 & 0.927 & 0.923 & 100 & 9.5 & 0.846 & 0.882 & 100 & 10.8 & 0.847 & 0.984\\
Krum & 25 & 5.1 & 0.916 & 0.916 & 0 & 13.6 & 0.587 & 0.853 & 0 & 13.7 & 0.483 & 0.956\\
Multi-Krum & 100 & 4.5 & 0.919 & 0.916 & 100 & 6.7 & 0.857 & 0.898 & 0 & 12.1 & 0.493 & 0.958\\
Norm clipping & 100 & 4.8 & 0.911 & 0.921 & 100 & 7.2 & 0.852 & 0.882 & 100 & 6.5 & 0.962 & 0.987\\
\bottomrule
\end{tabular}
\end{adjustbox}
\end{table*}

\subsection{A balanced federation}
With two clients per testbed (Fig.~\ref{fig:scheme}c, Table~\ref{tab:v4_balanced}), no testbed is a minority. Without attack Multi-Krum is then the best of the three rules on average (0.911 against 0.899 for FedAvg and 0.907 for norm clipping): it now drops one of the consumer clients in most rounds (34\% and 66\% of the rounds kept for the two) rather than the industrial one, which scores 0.976 against 0.922 with FedAvg. Under sign flipping by one consumer client, FedAvg collapses (0.050) and fine-tuning cannot repair it (0.069); Multi-Krum excludes the attacker in every round and is unharmed (0.909); norm clipping protects the medical and industrial clients but not the attacker's honest twin on CICIoT2023 (0.564, 0.868 after fine-tuning), whose update the attacker's reversed one cancels within their shared testbed. In this configuration and against this attack, Multi-Krum therefore kept every testbed and resisted the attacker, which points to under-representation as the cause of its cost in the second study. The change from 4:1:1 to 2:2:2 also changes the number of records per client and the geometry of the updates, so the experiment supports this explanation without isolating it, and it does not show that Multi-Krum is safe for every federation with two clients per kind of site.

\begin{table}[!t]\centering\scriptsize
\caption{Balanced federation (category task, two clients per testbed, 100 rounds, draws 0--2): test macro F1 per testbed without attack and with one CICIoT2023 client flipping the sign of its update (honest clients only), with and without one epoch of fine-tuning (FT). Shaded rows: green, best of the table; blue, best of each group (by mean macro F1 over the testbeds).}\label{tab:v4_balanced}
\begin{adjustbox}{max width=\textwidth}
\begin{tabular}{llrrrr}
\toprule
Aggregation & Setting & CICIoT2023 & CICIoMT2024 & CIC IIoT 2025 & Mean\\
\midrule
FedAvg & no attack & 0.918 & 0.858 & 0.922 & 0.899\\
FedAvg & sign flip & 0.000 & 0.122 & 0.028 & 0.050\\
\rowcolor{bestall}FedAvg & no attack, FT & 0.923 & 0.866 & 0.987 & 0.925\\
FedAvg & sign flip, FT & 0.000 & 0.169 & 0.037 & 0.069\\
\midrule
Multi-Krum & no attack & 0.878 & 0.879 & 0.976 & 0.911\\
Multi-Krum & sign flip & 0.881 & 0.882 & 0.964 & 0.909\\
\rowcolor{bestgrp}Multi-Krum & no attack, FT & 0.910 & 0.874 & 0.988 & 0.924\\
Multi-Krum & sign flip, FT & 0.910 & 0.874 & 0.986 & 0.923\\
\midrule
Norm clipping & no attack & 0.915 & 0.853 & 0.951 & 0.907\\
Norm clipping & sign flip & 0.564 & 0.877 & 0.967 & 0.803\\
\rowcolor{bestgrp}Norm clipping & no attack, FT & 0.920 & 0.863 & 0.986 & 0.923\\
Norm clipping & sign flip, FT & 0.868 & 0.868 & 0.967 & 0.901\\
\bottomrule
\end{tabular}
\end{adjustbox}
\end{table}

\subsection{How much fine-tuning}
One epoch of fine-tuning on the client's own round sample brings FedAvg from 0.905 to 0.926 macro F1 averaged over the testbeds, most of it on the industrial client (0.948 to 0.988); two, five or ten epochs add nothing (0.925--0.927) (Table~\ref{tab:v4_ft}). FedPer, which already keeps its last layer on each client, gains 0.3 points from one epoch and loses from more. In this full-data setting one epoch is a sufficient, low-cost choice, not a general optimum: with scarce data (Section~\ref{sec:v4}) FedYogi gains from five epochs (0.789 after one, 0.851 after five).

\begin{table}[!t]\centering\scriptsize
\caption{Fine-tuning budget (category task, six clients, 100 rounds, draws 0--2): test macro F1 per testbed after 0--10 epochs of fine-tuning the final model on each client's own round sample. A separate run of the second study's configuration with the same seeds: it reproduces draw 0 within 0.001 but differs by up to 1.2 points on draws 1--2, the run-to-run variation that the seed does not fix, so FedAvg without fine-tuning scores 0.905 here against 0.909 in Table~\ref{tab:v3_category}. Shaded rows: green, best of the table; blue, best of each group (by mean macro F1 over the testbeds).}\label{tab:v4_ft}
\begin{adjustbox}{max width=\textwidth}
\begin{tabular}{lrrrrr}
\toprule
Aggregation & FT epochs & CICIoT2023 & CICIoMT2024 & CIC IIoT 2025 & Mean\\
\midrule
FedAvg & 0 & 0.905 & 0.862 & 0.948 & 0.905\\
FedAvg & 1 & 0.915 & 0.874 & 0.988 & 0.926\\
FedAvg & 2 & 0.916 & 0.871 & 0.987 & 0.925\\
\rowcolor{bestgrp}FedAvg & 5 & 0.915 & 0.878 & 0.987 & 0.927\\
FedAvg & 10 & 0.916 & 0.873 & 0.984 & 0.925\\
\midrule
FedPer & 0 & 0.923 & 0.883 & 0.989 & 0.932\\
\rowcolor{bestall}FedPer & 1 & 0.923 & 0.894 & 0.989 & 0.935\\
FedPer & 2 & 0.923 & 0.880 & 0.988 & 0.931\\
FedPer & 5 & 0.923 & 0.879 & 0.988 & 0.930\\
FedPer & 10 & 0.922 & 0.875 & 0.987 & 0.928\\
\bottomrule
\end{tabular}
\end{adjustbox}
\end{table}

\subsection{A site that joins after training}
When one testbed is left out of training (Fig.~\ref{fig:scheme}d), the federated model of the other two scores 0.49--0.59 macro F1 on it, no better than central training on the same two testbeds (0.48--0.60): neither has seen its attack categories in its traffic (Table~\ref{tab:v4_newcomer}). Fine-tuning the federated model on a few labelled records of the newcomer gives no reliable head start over training a new model from scratch on the same records. With 100 records per label and 5 epochs the federated start is worse on all three testbeds (by 0.011--0.132), with 20 epochs it helps the medical testbed (0.839 against 0.806) and is level on the two others, and with 1,000 records per label the two are within 0.022. The newcomer, and the model trained from scratch on its records, use the federation's input scaler, computed from the training clients' round-0 samples only, so no statistic of the newcomer enters training. FedYogi's model, fine-tuned in the same way, starts at the same level (0.50--0.59) and ends equal or lower (for example 0.650 against 0.762 for FedAvg on CICIoT2023 with 100 records per label and 5 epochs). A new site needs labelled records of its own attacks, and it gets the same accuracy from them whether or not it starts from the federation's model.

\begin{table*}[!t]\centering\scriptsize
\caption{A testbed that joins after training (category task, the two other testbeds federated with FedAvg over 100 rounds, draws 0--2): test macro F1 of the newcomer with the federated (FedAvg) or central model as is, and after fine-tuning the federated model on 100 or 1,000 of its records per label (benign three times as many) for 5 or 20 epochs (FL+FT), against a model trained from scratch on the same records.}\label{tab:v4_newcomer}
\begin{adjustbox}{max width=\textwidth}
\begin{tabular}{lrrrrrrrrrr}
\toprule
Newcomer & \multicolumn{2}{c}{No records} & \multicolumn{2}{c}{100/label, 5 ep.} & \multicolumn{2}{c}{100/label, 20 ep.} & \multicolumn{2}{c}{1000/label, 5 ep.} & \multicolumn{2}{c}{1000/label, 20 ep.}\\
\cmidrule(lr){2-3}\cmidrule(lr){4-5}\cmidrule(lr){6-7}\cmidrule(lr){8-9}\cmidrule(lr){10-11}
 & FedAvg & Central & FL+FT & Scratch & FL+FT & Scratch & FL+FT & Scratch & FL+FT & Scratch\\
\midrule
CICIoT2023 & 0.586 & 0.599 & 0.762 & 0.773 & 0.833 & 0.830 & 0.860 & 0.863 & 0.884 & 0.887\\
CICIoMT2024 & 0.527 & 0.574 & 0.655 & 0.787 & 0.839 & 0.806 & 0.855 & 0.833 & 0.855 & 0.845\\
CIC IIoT 2025 & 0.492 & 0.482 & 0.870 & 0.926 & 0.953 & 0.956 & 0.960 & 0.962 & 0.966 & 0.963\\
\bottomrule
\end{tabular}
\end{adjustbox}
\end{table*}

\subsection{A data-poor site}
The medical client of the second study holds as many records as it needs; a real hospital network may hold few labelled attacks. With only 5\% of its training records (12,305) for the CICIoMT2024 client, its own local MLP falls from 0.901 to 0.847 macro F1 and its local XGBoost from 0.894 to 0.879, while the other testbeds score as before or slightly higher (Table~\ref{tab:v4_scarce}). The federation does not make up for the missing records. Its global FedAvg model scores 0.593 on that client and flags 38.4\% of its benign records; FedYogi scores 0.722. The personalised methods keep the client at the level of its local model (FedPer 0.862, Ditto 0.845), and one epoch of fine-tuning brings FedAvg to 0.858, with 0.9\% of benign records flagged and 0.1\% of attack records missed; after one epoch of fine-tuning, every method flags 0.8--1.5\% of benign records and misses at most 0.2\% of attacks, as the local models do (0.7--1.0\% and 0.1\%). Five epochs bring every method to 0.851--0.864 (their error rates were not recorded separately). The full-data scores use three draws and the scarce-data scores two. The best of these exceeds the local MLP by 0.017 but stays below the local XGBoost model (0.879). For a site with few records, the federation serves it only with personalisation or fine-tuning, and it adds little over a well-chosen local model.

\begin{table*}[!t]\centering\scriptsize
\caption{A data-poor medical site (category task, six clients, 100 rounds): test macro F1 of the CICIoMT2024 client with its full training data (draws 0--2) and with 5\% of its training records (12,305; draws 0--1), with its benign false-positive rate and its share of attack records predicted benign (missed), both in \%, as is and after one (FT) or five (FT5) epochs of fine-tuning. Local and central models are trained on the same records. Shaded rows: green, best of the table; blue, best of each group (by best macro F1 of the data-poor client).}\label{tab:v4_scarce}
\begin{adjustbox}{max width=\textwidth}
\begin{tabular}{lrrrrrrrrr}
\toprule
Model & \multicolumn{2}{c}{Full data} & \multicolumn{3}{c}{Scarce, as is} & \multicolumn{3}{c}{Scarce, FT (1 epoch)} & Scarce, FT5\\
\cmidrule(lr){2-3}\cmidrule(lr){4-6}\cmidrule(lr){7-9}\cmidrule(lr){10-10}
 & F1 & F1, FT & F1 & FPR & Missed & F1 & FPR & Missed & F1\\
\midrule
Local MLP & 0.901 & -- & 0.847 & 0.8 & 0.1 & -- & -- & -- & --\\
\rowcolor{bestall}Local XGBoost & 0.894 & -- & 0.879 & 0.7 & 0.1 & -- & -- & -- & --\\
Central MLP & 0.866 & -- & 0.848 & 1.0 & 0.1 & -- & -- & -- & --\\
\midrule
FedAvg & 0.861 & 0.881 & 0.593 & 38.4 & 0.8 & 0.858 & 0.9 & 0.1 & 0.859\\
FedYogi & 0.841 & 0.874 & 0.722 & 1.4 & 0.1 & 0.789 & 1.1 & 0.1 & 0.851\\
FedPer & 0.878 & -- & 0.862 & 0.8 & 0.4 & 0.862 & 0.8 & 0.2 & 0.862\\
\rowcolor{bestgrp}Ditto & 0.867 & -- & 0.845 & 1.2 & 0.1 & 0.850 & 1.5 & 0.0 & 0.864\\
\bottomrule
\end{tabular}
\end{adjustbox}
\end{table*}

\subsection{Adaptive and targeted attacks}
Table~\ref{tab:v4_adaptive} replaces the sign-flipping client of the second study by attacks designed to pass robust rules, on the binary task. In ``a little is enough'' (ALIE)~\cite{baruch2019alie} two consumer clients send the mean of the honest updates shifted by one standard deviation, coordinate by coordinate, so that they stay inside the spread of honest updates; in inner-product manipulation (IPM)~\cite{xie2020ipm} they send $-0.5$ times the honest mean; in targeted label poisoning, which uses no trigger, one client relabels its DDoS records benign. The simulation gives the ALIE and IPM attackers the honest clients' updates of each round, an omniscient attacker beyond the threat model of Section~\ref{sec:m_threat}. At these strengths, one per attack and chosen to keep the malicious updates within or near the spread of the honest ones (their detectability was not tested), none of the attacks harms FedAvg, FedMedian or norm clipping: their honest clients' macro F1 stays within 0.006 of the attack-free value, and their benign false-positive rates are no higher than in the attack-free runs of the second study. All columns use draws 0--1. IPM harms Multi-Krum: its honest clients fall from 0.929 to 0.841 with 27.6\% of benign records flagged, because the two attackers' updates, which are close to each other, change which honest clients Multi-Krum keeps. Two colluding attackers exceed the single attacker ($f=1$) for which Krum and Multi-Krum are configured, and with $f=2$ the condition $n>2f+2$ fails for six clients, so this result shows the behaviour of the configured variant, not a violation of a guarantee. One epoch of fine-tuning brings every aggregation to 0.983 under IPM. The overall effect of targeted label poisoning is small (0.968--0.976); its targeted effect was measured on the honest clients' DDoS test records, recovered from the saved predictions (Table~\ref{tab:v4_ddos}). The attack does not succeed at this strength: FedAvg misses 0.39\% of the DDoS records of the honest CICIoT2023 clients against 0.18\% without attack, and the other aggregations 0.17--0.25\% against 0.13--0.17\%, of the same order as under ALIE and IPM, which do not target DDoS (0.16--0.29\%); on the medical and industrial clients at most 0.05\% are missed in any setting. One relabelling client among six, whose DDoS records are a small part of every round, does not teach the federation to pass DDoS traffic.

\begin{table*}[!t]\centering\scriptsize
\caption{Effect of the targeted relabelling (binary task, six clients, 100 rounds, draws 0--1): share (\%) of the DDoS test records of the honest CICIoT2023 clients predicted benign without attack (second study), under ALIE and IPM, which do not target DDoS, and when one client relabels its DDoS records benign; share of the other attack records predicted benign under the targeted attack; and the largest DDoS miss rate on the medical and industrial clients in any setting. From the saved test predictions.}\label{tab:v4_ddos}
\begin{adjustbox}{max width=\textwidth}
\begin{tabular}{lrrrrrr}
\toprule
Aggregation & \multicolumn{4}{c}{DDoS missed, CICIoT2023 (\%)} & Other attacks & DDoS, other\\
\cmidrule(lr){2-5}
 & No attack & ALIE & IPM & Targeted & missed, targeted & testbeds (max)\\
\midrule
FedAvg & 0.18 & 0.19 & 0.28 & 0.39 & 4.91 & 0.01\\
FedMedian & 0.13 & 0.19 & 0.16 & 0.17 & 3.86 & 0.01\\
Multi-Krum & 0.14 & 0.17 & 0.29 & 0.17 & 4.12 & 0.05\\
Norm clipping & 0.17 & 0.19 & 0.29 & 0.25 & 4.64 & 0.02\\
\bottomrule
\end{tabular}
\end{adjustbox}
\end{table*}

\begin{table*}[!t]\centering\scriptsize
\caption{Adaptive and targeted attacks (binary task, six clients, 100 rounds): mean test macro F1 and benign false-positive rate (\%) of the honest clients, averaged over their testbeds (the attackers' testbed CICIoT2023 through its honest clients). ALIE and IPM: two CICIoT2023 clients send the honest mean shifted by one standard deviation, or $-0.5$ times the honest mean; targeted label poisoning (no trigger): one CICIoT2023 client relabels its DDoS records benign. All columns: draws 0--1 (no attack: the second study's runs of these draws). IPM, FT: after one epoch of fine-tuning. Shaded rows: green, best of the table (by mean macro F1 over the four settings).}\label{tab:v4_adaptive}
\begin{adjustbox}{max width=\textwidth}
\begin{tabular}{lrrrrrrrrr}
\toprule
Aggregation & \multicolumn{2}{c}{No attack} & \multicolumn{2}{c}{ALIE ($z=1$)} & \multicolumn{2}{c}{IPM ($\epsilon=0.5$)} & \multicolumn{2}{c}{Targeted} & IPM, FT\\
\cmidrule(lr){2-3}\cmidrule(lr){4-5}\cmidrule(lr){6-7}\cmidrule(lr){8-9}
 & F1 & FPR & F1 & FPR & F1 & FPR & F1 & FPR & F1\\
\midrule
\rowcolor{bestall}FedAvg & 0.976 & 2.7 & 0.975 & 2.5 & 0.977 & 1.5 & 0.976 & 2.0 & 0.983\\
FedMedian & 0.967 & 6.1 & 0.967 & 4.9 & 0.965 & 4.3 & 0.969 & 5.4 & 0.983\\
Multi-Krum & 0.929 & 10.0 & 0.962 & 7.0 & 0.841 & 27.6 & 0.968 & 5.4 & 0.983\\
Norm clipping & 0.972 & 4.1 & 0.974 & 2.7 & 0.976 & 1.8 & 0.976 & 2.5 & 0.983\\
\bottomrule
\end{tabular}
\end{adjustbox}
\end{table*}

\section{Discussion}\label{sec:discussion}
The three studies answer the two questions of the introduction from several sides. This section draws them together: when federation is worth its cost, which aggregation to choose, what robustness costs under heterogeneity, how to handle false alarms, what distillation gives, and the limits of the study.

\subsection{When federation helps}\label{sec:d_when}
For a client that only needs to detect attacks on its own network, its own local model was as good as any shared model in these experiments, except on the industrial client, where personalisation and fine-tuning gained 1.4--1.8 points. Federation is worth its cost when one model has to serve sites whose traffic it has not seen in training; the cross-testbed results show what happens without it. A site with too little labelled data of its own is not automatically helped: with few records the medical client loses most with the global FedAvg model, and personalisation or fine-tuning only brings it to the level of its own model, which a local XGBoost model still exceeds (Section~\ref{sec:v4}).

\subsection{Choice of aggregation}\label{sec:d_agg}
Among the methods that give every client the same model, FedAvg, FedAdam and FedYogi are the most even across clients and tasks; the drift-correcting FedNova, FedDyn and FedProx lose the industrial client. Where each client may keep a part of the model, FedPer or one epoch of local fine-tuning reaches the average accuracy of the clients' own models, gaining on the industrial client and losing on the medical one. The coordinate-wise median favours the clients that form the majority, and it is not a safe default for heterogeneous clients.

\subsection{Robustness has a price under heterogeneity}\label{sec:d_rob}
A robust aggregation cannot tell an attacker from an honest client whose traffic differs from the rest. Without attack, Krum and Multi-Krum exclude the industrial client, as their recorded selections show, and the coordinate-wise median and the trimmed mean pull it towards the majority, while the geometric median and norm clipping keep it; under attack, Multi-Krum and the coordinate-wise rules discard the attacker instead and recover. Of the rules tested, norm clipping is the one whose cost without attack is small (0.6 points) and which resists the sign-flipping client; the geometric median keeps the industrial client but gives way slightly under sign flipping. A federation of different testbeds that expects few attackers should prefer a rule that shrinks distant updates over one that discards them. The cost of discarding comes from representation: with two clients per testbed (Section~\ref{sec:v4}) Multi-Krum keeps every testbed, beats FedAvg without attack and resists sign flipping, while an inner-product attack by two colluding clients turns it against honest clients. Norm clipping is competitive in the unbalanced federation, with and without a sign-flipping client, but under sign flipping in the balanced federation it loses the attacker's testbed (0.564 against 0.881 for Multi-Krum; means 0.803 and 0.909). One epoch of local fine-tuning repairs much of what the rules lose without attack, but not the collapse of FedAvg under sign flipping (0.069 after fine-tuning).

\subsection{False alarms}\label{sec:d_fa}
The federated models' benign false-positive rate on CIC IIoT 2025 at the default threshold (several percent in binary detection) is an operational limit that macro F1 hides. A threshold set by each client on benign records of its own training period removes most of it for the aggregations whose model separates the client's records, and it needs no change to the federation.

\subsection{Distillation}\label{sec:d_kd}
Neither distillation from a boosting teacher kept on each client nor distillation from the global model during fine-tuning improves the federated models in general. The first gains on some pairs of aggregation and client and loses on others; the second holds back the adaptation that fine-tuning brings.

\subsection{Limitations}\label{sec:d_lim}
The scores refer to the release's rule-derived reference labels and to capped test samples, not to verified malicious intent or to the prevalence of alerts in a real network. The MLP structure and the federated settings were tuned on the category task and reused for the binary task. The validation hold-out is drawn at random within each client's training side, so it can share capture pieces with the training pool, and the update-selection diagnostics (Table~\ref{tab:v4_select}) were recorded for one draw. The conclusions on distillation hold for the settings chosen by central validation. Three clients are few for the median and for the server optimisers; the second study has six, four of which come from one testbed, so the majority that the robust rules protect is the consumer testbed, and the four consumer clients are random parts of one testbed, not independent networks; the robust rules' cost to the minority testbeds may depend on this 4:1:1 representation. The first study stops at 40 rounds, with a 100-round check of three aggregations on the category task; the second runs 100 rounds without teacher distillation. Every client takes part in every round. The poisoning studies use at most two attackers; the adaptive attacks are run at one strength each and on the binary task, attacks optimised against a given robust rule~\cite{fang2020local} are not run, and the reconstruction of training records from shared updates~\cite{zhu2019dlg} is not studied. The newcomer study fine-tunes only FedAvg's and FedYogi's models; a newcomer of a testbed already represented in the federation is not tested. SCAFFOLD is not among the compared aggregations: rerun with plain SGD local steps, as its control variates assume, and with the local learning rate (0.05, 0.2 or 0.5) and the local epochs (1, 2 or 5) chosen on the validation hold-out, it reaches a validation macro F1 of at most 0.21 and a test macro F1 of 0.48--0.74 per testbed after 100 rounds (category task, draws 0--2), against 0.86--0.95 for FedAvg; it did not produce a useful model with these clients and settings. The comparison is exploratory and does not show that SCAFFOLD is unsuitable in general. The tree ensembles are reported as references only, because they cannot be aggregated weight by weight.

\section{Conclusion}\label{sec:conclusion}
Three real IoT testbeds, used as federated clients and scored on the test side of a time-block split, show that a detector trained on one testbed does not transfer to the others, and that federated training of one MLP across them costs 0.9--1.6 macro-F1 points against pooling the data for the best aggregations (FedAdam and FedYogi) on attack categories after 40 rounds, with a large increase of false alarms on the industrial client in binary detection. Over 100 rounds this cost disappears on the industrial client for FedAvg and FedYogi and narrows on the consumer client, but remains on the medical client. With six clients, a personalised federation (FedPer) or one epoch of fine-tuning on each client reaches the clients' own models on average, gaining on the industrial client and losing 2--2.3 points on the medical one, and a false-alarm threshold set by each client brings the industrial client's false-positive rate near 1\%. Byzantine-robust aggregations protect against a client that sends reversed updates, which breaks FedAvg, but when nobody attacks Krum and Multi-Krum discard the industrial client, a minority of one, and the coordinate-wise rules pull it towards the majority; with two clients per testbed Multi-Krum keeps every testbed and resists sign flipping, but an inner-product attack by two colluding clients harms it, and norm clipping is competitive in the unbalanced federation but loses the attacker's testbed under sign flipping in the balanced one. One epoch of local fine-tuning is a sufficient low-cost choice with full data and repairs most losses without attack, and a site that joins after training gains no reliable head start from the federation's model over training on its own few labelled records. A site that takes part with few records gains little either: the global model serves it badly, and personalisation or fine-tuning only matches its own model. Distillation, from boosting teachers or from the global model, is not a general remedy. Each client's own model remains strong on its own traffic, so federation should be judged by what it gives to clients without suitable data of their own, by its false alarms after per-client calibration and by its behaviour under attack.

\section*{Data and code availability}
The records are release~1.3 of IoT-PRISM, openly available on Zenodo (\href{https://doi.org/10.5281/zenodo.24382005}{10.5281/zenodo.24382005}) under the CC BY 4.0 licence~\cite{datadescriptor,noura2026iotprism}. The code (MIT licence), configurations and per-run results are available from the corresponding author on reasonable request.

\ifblind\else
\section*{CRediT authorship contribution statement}
{Hassan N. Noura: Conceptualization, Methodology, Software, Investigation, Data curation, Formal analysis, Visualization, Supervision, Project administration, Writing -- original draft. Ola Salman: Conceptualization, Validation, Data curation, Formal analysis, Visualization, Supervision, Project administration, Writing -- review \& editing.}
\fi

\section*{Declaration of competing interest}
{The authors declare that they have no known competing financial interests or personal relationships that could have appeared to influence the work reported in this paper.}

\section*{Funding}
{This research did not receive any specific grant from funding agencies in the public, commercial, or not-for-profit sectors.}

\section*{Declaration of generative AI and AI-assisted technologies in the manuscript preparation process}

{During the preparation of this work the authors used Claude (Anthropic) to assist with language correction. After using this tool, the authors reviewed and edited the content as needed and take full responsibility for the content of the published article.}

\bibliographystyle{elsarticle-num-names}
\bibliography{refs}
\end{document}